# *UsersFirst*: A User-Centric Threat Modeling Framework for Privacy Notice and Choice

**Version: 1.1**

**Last updated November 25, 2025**[1]

Norman Sadeh, Lorrie Cranor, Hana Habib, Tian Wang, Alexandra Li, Prahaldh Chandrahasan, Brooke Gong, Geetika Gopi, Anika Jain, Seo Young Ko, Ray Liu, Yash Maurya, Joanne Pon, Yanhao Qiu, Miguel Rivera-Lanas, Ziping Song

Carnegie Mellon University

*Work funded by the PwC Digital Transformation and Innovation Center**

## 1. Motivations and Objectives of the *UsersFirst* Framework

In today’s data economy, many products, services, and business processes are powered by data. The rapid adoption of AI is further fueling our dependence on the collection and use of personal data across increasingly complex and diverse dataflows. Concurrently, new data governance regulations impose increasingly stringent requirements on the collection and use of data. This includes more specific obligations to disclose various data practices and the need to provide data subjects with more comprehensive sets of choices or controls. Penalties for not complying with these requirements have also become significantly steeper. As regulations (and their interpretations) continue to evolve, including the introduction of age-appropriate codes of practice or emerging regulations on AI, privacy compliance has never been so complex and yet also so important.

In this context, organizations are looking for guidance to help them identify and mitigate potential privacy risks in a systematic and consistent way, including guidance on how to document their analysis. Such documentation can make a big difference when a company is audited, helping demonstrate that each decision was carefully considered. It can also help organizations revisit earlier decisions as regulations or their interpretations evolve. In addition, as products and services evolve over time, such documentation also makes it significantly easier to review earlier decisions and determine whether they may need to be

1 First published at UsersFirst.io on November 25, 2025. This arXiv version combines the framework document and Appendix A into a single file and corrects minor typographical errors; the content is otherwise unchanged.

revisited. Recently, privacy threat modeling frameworks have been introduced that aim to provide organizations with this type of guidance. They include frameworks such as LINDDUN [1,6], the NIST Privacy Framework [2], or more recently MITRE’s Panoptic framework [3]. While they each have their merits and are seeing some initial adoption, their guidance on the effectiveness of notices and choices remains limited. Yet, recent regulations are increasingly emphasizing Privacy-by-Design (PbD) principles, including the need to move beyond perfunctory notices and choices and instead adopt a user-centric perspective that offers consumers notices and choices that are truly effective. These new expectations are bolstered by an increasingly large body of research documenting the ineffectiveness and manipulative effects of many common implementations of privacy notices and choice interfaces [4,5,9].

The *UsersFirst* Privacy Threat Modeling framework is intended to supplement existing privacy threat modeling frameworks and to support organizations in their analysis and mitigation of risks associated with the absence or ineffectiveness of notice and choice interfaces. Rather than treating privacy notices and choices as mere checkboxes that one needs to tick for compliance, this framework revolves around user-centric interpretations of these requirements. It is intended to reflect an emerging trend in privacy regulations where perfunctory approaches to notices and choices are no longer sufficient, and where instead notices and choices are expected to be noticeable, usable, unambiguous, devoid of deceptive designs, and more. This framework is designed to accommodate organizations with different objectives and resources instead of aiming to impose rigid, one-size-fits-all requirements. It provides organizations with a systematic methodology to identify and mitigate potential threats while affording them the autonomy to determine their own acceptable risk thresholds, establish their own standards, and determine how much effort they can devote to going above and beyond minimal compliance requirements. As such UsersFirst also offers a gauge that organizations can use to assess their own practices and provides a framework that organizations can use to regularly revisit their commitment to privacy and raise the bar for themselves. Our framework itself is expected to evolve as our understanding of what it takes to design effective notices and choices continues to deepen. *Privacy governance is a journey, rather than a destination.*

This document provides an overview of the UsersFirst framework, introducing key concepts and outlining the steps associated with the methodology. The document also includes pointers to more in-depth documentation, including definitions and illustrations of key concepts (Appendix A). Case studies illustrating the use of the framework are also available on the UsersFirst portal [30].

# *2.* UsersFirst Overview

UsersFirst revolves around a two-phase methodology (Figure 1), where organizations identify and design notices and choices (“Design Phase”) and then evaluate the resulting designs against a taxonomy of user-oriented threats (“Analysis Phase”). Results of this analysis are used to inform design revisions intended to mitigate these threats. **Organizations with an existing system or prototype can jump straight to the Analysis Phase.**

While the framework outlines an overall process to identify and design effective privacy notices and choices, at its core, it consists of a taxonomy of user-oriented threats intended to help organizations systematically analyze privacy notices and choices and identify areas where they fall short. Threats here are deficiencies in the design of the notices and choices. The methodology involves systematically asking a series of questions, with these questions designed to reveal areas where notices or choices fail to adequately support users. The framework is grounded in research in usable privacy over the past twenty years. It is anchored in usability evaluation methods, with a focus on usage scenarios/contexts a system is intended to support and the need for users to be able to effectively take advantage of relevant privacy notices and choices within the context of these scenarios.

As depicted in Figure 1, the UsersFirst framework revolves around a *design phase* and an *analysis phase.* The design phase offers a structured approach to identifying requirements and producing notices and choices to meet these requirements in a user-focused way. The analysis phase is intended to surface potential threats or deficiencies in notices and choices, whether designed through UsersFirst or another process and identify potential mitigations to address these threats. The process may need to be repeated until all threats have been adequately addressed.

**Phase 1: Design Phase**

In the initial design phase, the organization is expected to identify data practices that data subjects (“users” in the Framework[2]) should be notified about and possibly given control over (“choices”), identify

2 When an organization informs a data subject about a given data practice and/or provides that data subject with the ability to possibly control some elements of that data practice, the data subject becomes a “user” of the corresponding notice and/or the corresponding choice interface. Our use of the term “users” refers to this view of the data subject as a user of a privacy notice and/or privacy choice interface and our emphasis on the usability of these notice and choice interfaces.

user interface “touchpoints” through which these notices and choices will be made available (e.g., pop-ups, dashboards, QR codes, buttons, etc.), and eventually design the actual notices and choices for each touchpoint. This includes designing textual, visual, and possibly other relevant elements (e.g., auditory elements, buttons on a device).

Phase 1 of the framework is intended to help organize the identification and design of privacy notices and choices. While the framework does apply to privacy policies and can be used to improve the organization and presentation of disclosures and choices in privacy policies, it is primarily intended to supplement notices and choices found in privacy policies. As is well known, “privacy policies are written by lawyers, for lawyers” [31], and typically do little to actually help data subjects (e.g. [32,33,34]). UsersFirst focuses on the design of **practical notices and choices** intended to actually be noticed, read, understood, and used by users. Think for instance of a mobile app, which beyond its privacy policy, might include additional notices and choices to help users manage their privacy (e.g., privacy labels summarizing key data practices, privacy settings accessible through a permission manager/dashboard, privacy nudges designed to remind people about the collection of their data, etc.).

UsersFirst assumes that the organization has already built an inventory of sensitive data collected by its system and that it has already determined for how long data is retained, the purposes for which data is collected, who that data might be shared with, etc. Such an exercise needs to be done for the purpose of writing a privacy policy. Some organizations using frameworks such as LINDDUN may also have built dataflow diagrams detailing their data practices. UsersFirst does not impose a particular methodology here but instead assumes that the organization has built an inventory of relevant data practices. The first step in the design phase is to identify the data practices for which the organization needs to provide users with notices and choices. Overall, determining what practices to inform users about and what choices to give revolves around **three sets of considerations:**

1. **Regulatory** disclosure requirements and privacy choices mandated by applicable regulations
2. **Corporate policies** that may internally specify additional requirements when it comes to determining what additional practices to communicate to users and what additional choices to give them (e.g., for the sake of building trust with customers)
3. **Contextual integrity** considerations, where the organization aims to develop a deeper understanding of the notices and choices users would expect to be given (e.g., through focus groups)

The output of this first step is in the form of a *Notices and Choices* table that enumerates the notices and choices to be supported. The next step in the process involves identifying the contexts in which different users should be given access to these notices and choices. The resulting *Users & Contexts* table combined with the specific notices and choices to be communicated to users in different contexts inform the determination of interactions (or “touchpoints”) needed to communicate the notices and choices to users in relevant contexts. This is captured in the form of a *Touchpoint Table*. A touchpoint can be any type of interaction with a user, whether through a traditional webpage, a screen in a mobile app, a voice assistant, a prominent sign with a QR code, a haptic interface, and more. Finally, once each notice and choice has been mapped onto one or more touchpoints, one needs to design the actual notice or choice (e.g., specific language, specific appearance and placement, specific options offered as part of a choice). The end result is a collection of context-specific notices and choices, where each required notice and each required choice has been designed to be accessible in each of the contexts relevant to that notice or choice. For instance, a choice to opt out of the sale of information inferred from footage collected about someone in a store may require a design for presentation on the store’s webpage, and another design for presentation to shoppers before they enter the store and while they shop at the store, as these two different contexts require different touchpoints.

In principle, an organization will want to build comprehensive Notices and Choices tables. In practice some organizations may prioritize the notices and choices to which they apply the UsersFirst framework. For instance, an organization may determine that some data practice disclosure requirements do not warrant disclosure beyond the text of their privacy policy. Some organizations may decide to focus more specifically on notices and choices for which they deem their privacy policy to be insufficient (e.g., based on regulatory requirements, based on a decision to make some notices and choices easier to notice and access, or based on user studies showing that users would expect notices and choices to be more visible and/or easier to access).

It is also expected that many organizations using the UsersFirst framework for the first time will start from an existing system, in which case Phase 1 can be limited to (a) the identification of the specific notices and choices to be supported (*Notices & Choices* Table), and (b) the different users and contexts for which each notice and choice needs to be made available (*Users & Contexts Table*).

## Phase 2: Threat Analysis Phase

Once specific notices and choices have been designed for each relevant touchpoint, these notices and choices are evaluated according to an extensive taxonomy of threats. This taxonomy of threats captures elements of notices and choices that are ineffective, confusing, misleading, and generally inadequate. Mitigation of possible threats typically involves revisiting decisions made in earlier steps such as revising the design of notices and choices selected for presentation to users in different contexts (e.g., language, placement, granularity, icons, sound), or adding or modifying some touchpoints. UsersFirst may require iteratively revisiting one or more steps until all threats are satisfactorily resolved.

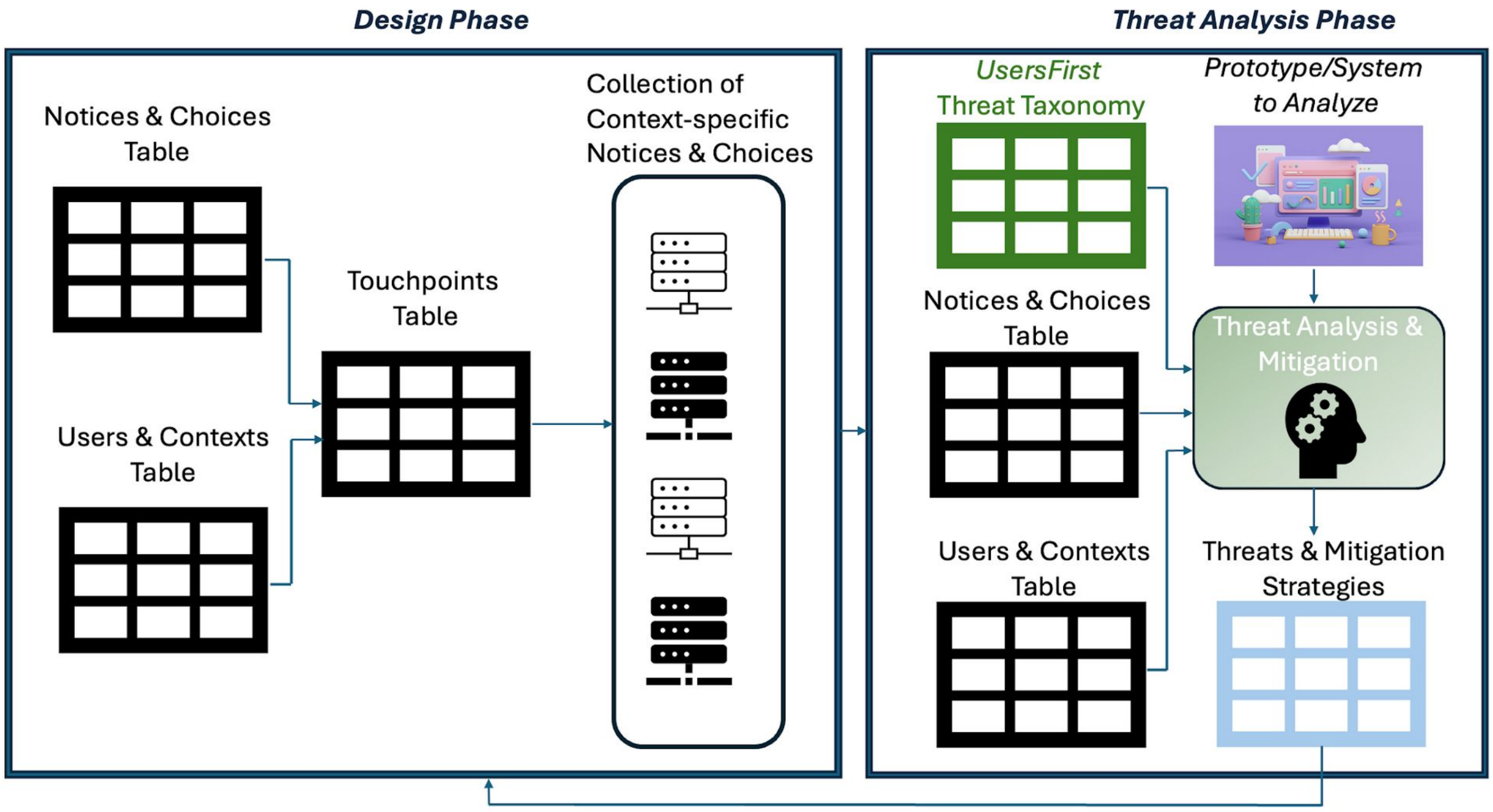

**Figure 1. Overall Methodology:** A Design Phase is followed by a Threat Analysis Phase where threats are identified and categorized. These threats and possible mitigation strategies are fed back into a redesign process to remedy identified threats. Organizations with existing products or prototypes can jump directly to the Threat Analysis Phase.

The remainder of this document outlines the two phases involved in applying the UsersFirst framework along with the steps associated with each phase and tables used to support, track, and document the application of the framework.

# 3. Design Phase (Phase 1)

Designing effective notices and choices for a given system begins with 1) the identification of what notices and choices are needed or desired. It continues with 2) the identification of touchpoints intended to make these notices and choices easily accessible to users and finally proceeds to 3) the actual design of these notices and choices, including the presentation and language used to communicate them. These three steps should be informed by relevant regulations as well as corporate policies that interpret these requirements in the organizational context and perhaps include provisions that exceed compliance requirements. Most importantly these steps should be informed by human-centric considerations, including understanding what types of notices and choices users expect to have available and when, what issues matter to them, and how to ensure that available notices and choices are effective. UsersFirst advocates taking a strong user-focused perspective when approaching each step, while recognizing that time and resource constraints may lead some organizations to forgo extensive human subject studies and instead rely on emerging design patterns to guide their process.

Ideally, an organization would rely on UsersFirst from the start, but obviously many products and services (or collectively “systems”) already exist. Thus, UsersFirst is also intended to support the analysis and redesign of existing systems. Organizations applying UsersFirst to the analysis of an existing system will likely complete only step 1 of Phase 1 before jumping straight to Phase 2.

## 3.1 Identification of Notice and Choice Requirements

Whether starting from an existing system or designing a new one, the first step should be for an organization to identify which notices and choices they need to implement. In the case of an existing system, an organization might identify notices and choices that are missing from their current implementation. The identification of notices and choices to be supported should reflect three sets of considerations:

1. Regulatory requirements
2. Corporate policies, including interpretation of regulatory requirements
3. User-oriented considerations (contextual integrity principles)

These considerations are further discussed below.

### 3.1.1 Regulatory Requirements

Identifying applicable legal and regulatory requirements involves determining and documenting the particular jurisdictions where the system will be deployed as well as the target users whose data will be collected. A system developed to collect data about people in the US and Europe will fall under the EU GDPR and under relevant federal (e.g., COPPA), state (e.g., CCPA), and local laws in the US. Each of these regulations comes with its own privacy disclosure and choice requirements. It is important to understand the differences and possible overlaps between these requirements and ensure compliance with all of them. An organization might customize its system for users based on their jurisdiction and comply only with the regulations applicable to each user. Alternatively, an organization might take the union of all these requirements across all applicable jurisdictions and commit to supporting the strongest requirements across the board, effectively setting up a high watermark for the organization and allowing all users to benefit, irrespective of the particular jurisdictions under which they fall. Such an approach will typically prove simpler to design and implement, as it does not require supporting different sets of rights in different jurisdictions, but it may also require foregoing some potential sources of revenue. The UsersFirst Framework does not seek to impose a particular view on what an organization should do. Nevertheless, we encourage organizations to think about how privacy regulations are evolving and recognize that recent trends are moving towards offering users more comprehensive notices and choices. Offering users in different jurisdictions different sets of rights can also be a source of confusion for users, who often see confusing sets of options that depend on where they reside.

### 3.1.2 Corporate Policies

Deciding whether to differentiate between users falling under different jurisdictions is one example of a corporate decision, with some organizations following a uniform approach across all their products and services, and others possibly adopting different approaches for different systems. Beyond such decisions, corporations have to grapple with how to interpret regulatory requirements that are often still very recent and may not be fully understood. There is often room for interpretation of how requirements should be implemented, with different organizations adopting different views, especially in the absence of court decisions or guidance from regulatory agencies. In addition, some organizations adopt more progressive or proactive approaches, going beyond minimalist interpretations of regulatory obligations and favoring policies that place greater emphasis on brand reputation and on building trust with consumers. These corporate policies may mandate that products and services support notices and choices that go beyond minimum regulatory requirements.

### 3.1.3 User-Oriented Considerations (Contextual Integrity Considerations)

Regulatory requirements and corporate policies set important baselines for notice and choice. However, these baseline policies might result in notices and choices that users find unsatisfactory. Research has shown that people’s privacy expectations and preferences are often complex, diverse, and highly context-dependent (e.g., see research on contextual integrity [18] and on modeling people’s privacy preferences and expectations, e.g., [19,20,24,25,26]). Each system, along with the specific users and contexts it is intended to support, will give rise to somewhat different sets of expectations and preferences. A user-centric approach would involve conducting user studies to understand user expectations and preferences for a specific system in order to inform the identification and design of privacy notices and choices. For example, while a regulation like CCPA may require a mobile app developer to disclose that it collects the precise geolocation of its users [8] and to allow users to also restrict the sharing of that information with some third parties (CCPA opt-out) [29], a focus group study may reveal that users do not have a good appreciation of the possible consequences associated with the sharing of their precise geolocation with these vendors. While not mandated under CCPA, an organization might decide that its notice should include additional information about these possible consequences (e.g., ability to infer where someone lives and, based on that information, further infer their likely income bracket or ethnicity). The organization might further decide that beyond offering users a “clear and conspicuous link” to their CCPA opt-out functionality, it will regularly send users an additional notification (sometimes referred to as a “privacy nudge”) designed to remind them about the sharing of their information and give them a chance to reflect on whether they still feel comfortable with that sharing [22,27,28].

The UsersFirst approach advocates conducting user studies to develop a deeper appreciation of people’s expectations when it comes to identifying specific practices that they would want to be notified about or have control over as well as the most effective way of doing so. While these studies are at the discretion of each organization, they are an important component of a user-centered design approach. User studies could be conducted as part of the overall design of the particular product or service or possibly as an additional effort. Focus groups and surveys are commonly used to inform the design of products and services and lend themselves to identifying privacy expectations and preferences. Think-aloud protocols where users are invited to interact with early prototypes (e.g., low-fidelity prototypes) in the context of tasks that are representative of those the product/service is intended to support can be useful ways to gather privacy preference information. In addition, interviews can include questions intended to understand what data practices users would expect a given product or service to engage in and to identify data practices likely to surprise them. The latter would be important to highlight in a privacy notice.

A user-centric analysis should recognize that the needs and expectations of users are not necessarily uniform. This includes in particular thinking about the specific needs of at-risk populations (e.g., children, older users, users with medical conditions, and more generally people who are at risk of possibly being discriminated against based on political or religious affiliations, sexual orientation, etc.). Accessibility is yet another relevant consideration, which will be especially important in the design phase.

***Sample questions:***

The following are sample questions that might be explored in a user study to inform the identification of additional notices and choices.

- What types of data do people believe the product/service is collecting and for what purpose?
- Are users surprised when informed about some of the particular data collected by a product/service and the purpose for that collection?
- Do users expect/care to be informed about specific data practices?
- Do users find some data practices objectionable? Would they want to be able to restrict some of these practices?
- Do answers to the above questions vary significantly between different groups of users or in different contexts of use?

**Notices to be Implemented**

| Notice Description | Bases | Additional Requirements | Comments (e.g., particular contexts to consider) |
| --- | --- | --- | --- |
| Collection of precise geolocation data | CCPA | “A business that collects a consumer’s personal information shall, at or before the point of | Beyond in-app notice and privacy label, a prominent notice should be placed at |
| | | <u>collection</u>, inform consumers as to the categories of personal information to be collected and the purposes for which the categories of personal information shall be used.” and also “whether that information is sold or shared” | the entrance of each store |
| History of geolocation data collected over the past 24 hours | Contextual Integrity (focus group) | Should be accessible through a privacy dashboard readily accessible from within the app | |
| … | … | … | … |

**Choices to be Implemented**

| Choice Description | Bases | Additional Requirements | Comments (e.g., particular contexts to consider) |
|---|---|---|---|
| Right to opt out of the sharing (“selling”) of location data with 3rd party advertisers | CCPA | Opt-out link should be “clear and prominent” | Ensure opt-out is clear and prominent across all contexts (e.g., physical store, website and mobile app). Support opt-out requests submitted via Authorized Agents. Opt-out right is sufficient when data subject is 16 or older. Opt-in required for data subjects between 13 and 16; parental consent required under the age of |
| | | | 13 |
| | | | |
| ... | ... | ... | ... |

**Figure 2.** Identification of privacy notices and choices to be implemented. Small <u>subset</u> of possible notices and choices as recorded in a “Notices and Choices” Table for a mobile app collecting shoppers’ precise geolocation data using Bluetooth sensors at physical store locations and sharing that data with 3rd party advertisers.

At the end of this process, an analyst will have identified a collection of privacy notices and choices the product should support. This information should be carefully documented. As shown in Figure 2, a pair of tables listing specific notices and choices is a particularly convenient format for recording this information. Each entry should include a description of the particular notice or choice, information indicating whether this notice or choice was identified as a result of a specific regulatory requirement, a particular corporate policy, or user studies. The table would ideally include an additional column with notes such as the particular context when the notice or choice might need to be presented to users or any additional insight about the way in which the notice or choice should be implemented (e.g., regulatory requirements about the prominence or accessibility of a notice or choice, insight about the particular language to use or concepts to refer to based on information collected through user studies).

## 3.2 Identification of Touchpoints

A key element in designing effective notices and choices is to ensure that they are sufficiently conspicuous and sufficiently easy to engage with. Here again, it is critical to think in terms of **usage scenarios** and more specifically think of the tasks and contexts within which users will interact with a given product or service. In particular, designers will want to identify a collection of “touchpoints” through which different notices and choices will be made available to users. *A* touchpoint is defined as any digital or physical mechanism designed to expose one or more notices and choices to users. Examples of touchpoints in the realm of privacy notices and choices include:

- A browser popup notifying a user that a privacy policy has changed

- A smartphone notification asking a user to provide consent or notifying them that Bluetooth sensors are tracking their whereabouts in a store
- A link to a privacy policy along with the privacy policy itself
- A physical button to turn off audio recording or video recording
- An indicator designed to let smartphone users know that their location was recently accessed
- A dashboard summarizing what information about a user has recently been collected and how to restrict some practices
- A cookie banner
- A physical sign to notify users entering a physical space about data collection in that space, possibly with a QR code to learn more and/or access some choices
- A privacy dashboard on a web portal or in a mobile app, possibly including a privacy label with entries summarizing salient data practices and corresponding privacy choices
- An audio message to announce that a call or videoconference is being recorded

In identifying relevant touchpoints a designer will want to ensure that at any point in time when engaging with a particular system, a user has access to prominent, easily accessible touchpoints that enable them to effectively take advantage of relevant notices and choices the organization makes available to them. While not all notices and choices are necessarily relevant to every context a user might find themselves in, it is important that one or more touchpoints be available for those notices and choices relevant to the user’s current context. Accordingly, the same notice or choice may need to be made available through multiple touchpoints to accommodate the needs of different contexts (e.g., voice-based touchpoints to accommodate hands-free contexts versus graphical touchpoints to accommodate other contexts). Collectively these touchpoints should be sufficient to effectively provide access to relevant notices and choices to users across the different contexts within which they will interact with a system. **The end result of this exercise should be a collection of touchpoints, including a description of the different contexts where they should be made accessible to users, and a collection of notices and choices to be made available through each touchpoint.** A tabular format offers a convenient way of organizing this information (see Figure 3 below for a sample table with a few entries).

| Touchpoint | Notice/Choice | Target User & Context | Implementation Notes |
| --- | --- | --- | --- |
| Smartphone Notification | Notice about the collection of precise | Users as they are about to enter the store | Supplement the notification with |
| | geolocation data using Bluetooth inside the store | | conspicuous signage and a QR code for people to download the mobile app |
| Website Opt-Out | CCPA Opt-out - opting out of the sale of location information, including inferences about the user’s interest in different products | User as they browse the company’s website | Needs to be synchronized with user’s mobile phone (e.g., add phone’s MAC address to block list or instruct user to deny Bluetooth access by store’s mobile app). Integrated with consent management platform. |
| Smartphone Opt-Out | CCPA Opt-out - opting out of the sale of location information, including inferences about the user’s interest in different products | Mobile phone users accessing the store’s mobile app or reviewing the mobile app’s permissions, or receiving a notification on their phone as they are about to enter the store (assuming they have already downloaded the app). This also includes users scanning the QR code at the entrance of the store and deciding to exercise their opt-out right. | Multiple touchpoints need to be supported, depending on whether the user directly accesses the app, or reviews the app’s permissions, or discovers the data practice as they are about to enter the store (e.g. scanning a QR code, or receiving a notification on their smartphone if they have already downloaded an app (e.g. app from the store, or generic privacy app that works with a number of companies)). Integrated with consent management platform. |
| Dashboard | The dashboard will list the dates and times when the user’s presence was recorded at different stores, a | The dashboard will be accessible through the company’s portal as well as through the mobile app. | Integrate with consent management platform and other relevant backend functionality (e.g., to review one’s |
| | summary of the specific inferences made based on this data, with whom that data was shared, a “do not sell” opt-out button and a delete my data button. | | data). |

***Figure 3.*** *A **Touchpoint Table** includes a list of touchpoints through which the system will expose notices and choices to users in different contexts. For each touchpoint, the table lists the specific notices and choices the touchpoint is intended to support and the particular contexts within which it is expected to expose these notices and choices to users. This figure illustrates a few entries of a possible touchpoint table, including a column designed to capture particular implementation requirements for a chain of stores collecting shoppers’ precise geolocation data using Bluetooth sensors at their physical store locations and sharing that data with 3rd party advertisers.*

## 3.3 Design of Privacy Notices and Choices

As each notice and choice has been mapped onto one or more touchpoints, now comes the issue of actually designing each notice and choice to ensure that it is easy to identify and use, that the language and other design elements (e.g., graphical elements, color choice, tone of voice) are clear, intuitive and easy to understand, that the options made available to users in choices are well aligned with the issues that matter to them and the options they would expect to be given (e.g., avoiding overly coarse options that bundle issues users have different preferences about, avoiding overlapping or redundant choices, etc.), and finally ensuring that notices and choices are presented in a non-manipulative fashion. Designing such notices and choices should ideally follow an iterative user-centered design approach, where design options are refined based on rapid evaluation with target users.

## 3.4 Accessibility Considerations

While this document does not specifically address how to design notices and choices that are accessible by people with disabilities, it goes without saying that UsersFirst strongly encourages ensuring that notices and choices be accessible to as wide a range of users as possible, including people with disabilities. A discussion of designs and techniques to increase accessibility is beyond the scope of this document and the reader is referred to the literature specializing in this area.

# 4. Analysis Phase - Threat Identification & Categorization (Phase 2)

In theory, if one carefully follows the methodology outlined for Phase 1, one would expect the resulting notices and choices to have few, if any, user-oriented privacy threats in their design. In practice, different organizations may invest different levels of effort in following the design steps outlined above. UsersFirst is not limited to helping organizations as they design new systems from scratch. Instead it is also intended to support the analysis of existing systems. Whether looking at an existing system or refining the design of a new one, UsersFirst relies on a taxonomy of user-oriented threats designed to help an organization systematically identify deficiencies in the notices and choices it exposes to users. This analysis phase requires starting from the **list of notices and choices** an organization wants to support - as detailed in Subsection 3.1. Ideally, such a list will be in the form of a table similar to the one in Figure 2. The analysis phase further assumes the availability of **a prototype**, possibly in the form of just a low fidelity prototype, **or an existing system**. It further requires a clear understanding of the **usage scenarios/contexts** associated with the system being analyzed. By usage scenarios, we do not mean to restrict ourselves solely to what would traditionally be viewed as interactions between a user and a system (e.g., a user browsing a website, accessing a mobile app, or controlling a smart speaker). Instead, in UsersFirst, usage scenarios extend to other people (“data subjects”) whose data is collected and who need to be notified of and possibly be given some control over the collection and use of their data. Examples here could include consumers in a store whose presence might be tracked by Bluetooth sensors or cameras, passengers in a car whose data might possibly be collected, or visitors to a home whose conversations might be recorded by a smart speaker they do not own and whose presence they are unlikely to suspect. *In other words, a **usage scenario** here is to be interpreted as **a data subject and a context** in which that data subject might be when the system needs to present them with a privacy notice or choice*. A **context** is defined by a set of attributes such as the task in which the user is engaged and the demands associated with that task (e.g., user attention, usage of one’s hands, etc.), the particular place where the user is (e.g. public or private venue, ambient noise, etc.), the particular channels available to communicate with the user, and more. It is important for designers to systematically think of each possible **context** where ”users” might come in contact with the system and might need to be presented with notices and/or choices. In the case of a prototype designed using UsersFirst, these different contexts will already have been identified as part of the identification of touchpoints required to communicate notices and choices, as discussed in Subsection 3.2. When analyzing an existing system, one designed without the benefit of the UsersFirst framework, the analyst will want to build a list of relevant contexts and users. The analysis conducted in Phase 2 aims among other things to identify whether some notices or choices are difficult to locate or access by some users in some contexts. When such threats are identified, mitigation may require the introduction of additional touchpoints or the inclusion of these notices and/or choices into existing touchpoints where they are not currently accessible.

## 4.1 The UsersFirst Threat Taxonomy

Figure 4 details the **taxonomy of user-oriented threats** considered in UsersFirst. As can be seen, these threats, which are further detailed here, fall under four broad categories:

1. Threats related to the **discovery and use** of privacy notices and choices
2. Threats related to the **comprehensibility** of privacy notices and choices
3. Threats related to the **adequacy of privacy choices** presented to users
4. Threats related to the presence of **manipulative elements** in privacy notices and choices

UsersFirst requires systematically considering the different contexts in which each notice and choice should be discoverable and accessible by users and systematically looking for the presence of threats. Some threats can be analyzed by considering a single notice or choice in a specific context, whereas others such as the possible presence of inconsistencies require taking a global approach. This is reflected in the “Process & Top-Level Questions” column in Figure 4, where some threats involve a process where one should “consider each context and each notice and choice relevant to that context” whereas other threats require taking a “global perspective.”

| **DISCOVERY AND USE** | |
| --- | --- |
| **Threat Names** | **Process & Top-Level Questions** |
| *[DU.1]* Nonexistent or Difficult to Locate or Access<br>*[DU.1.1]* Nonexistent notice/choice<br>*[DU.1.2]* Notice/choice difficult to locate<br>*[DU.1.3]* Notice/choice difficult to access - ineffective interaction channel | *Consider each context and each notice and choice relevant to that context. Is that notice/choice present and easy to locate/access?* |
| *[DU.2]* Ineffective Timing | *Consider each context and each notice and choice relevant to that context. Will the user be given access/be exposed to the notice or choice in time to effectively benefit from it?* |
| *[DU.3]* Scattered Presentation<br>*[DU.3.1]* Lack of Centralized Management<br>*[DU.3.2]* Decoupled Notice and Choice | *For contexts where multiple interfaces are required for effective privacy management, is there a centralized dashboard to review key privacy notices and access privacy choices? Are notices of data practices located near/next to available choices related to these* |
| | *practices (e.g., choice to restrict a given data practice)? Detection of this threat requires taking a global perspective (i.e., it typically requires considering multiple notices and choices or combinations of related notices and choices).* |
| *[DU.4]* Poor Organization, Formatting, or Presentation<br>*[DU.4.1]* Lengthy Text that Lacks Structure or Effective Navigation Aids<br>*[DU.4.2]* Too Much Effort to Access Necessary Information<br>*[DU.4.3]* Poorly Formatted Notices and Choices<br>*[DU.4.4]* Distracting Presentation Elements | *Consider each context and each notice and choice relevant to that context. Are relevant notices and choices easy to identify? Do users need to navigate through multiple levels of redirection? Are notices and choices poorly formatted or rendered ineffective due to distracting presentation elements (e.g., distracting visual or audio elements)?* |
| *[DU.5]* Dysfunctional components (links, buttons, switches, etc.) | *Consider each context and each notice/choice, as implemented/designed, and check whether it functions as intended.* |

| **COMPREHENSION** | |
|---|---|
| **Threat Names** | **Process & Top-Level Questions** |
| *[C.1]* Contradictory Statement(s) or Implementation(s)<br>*[C.1.1]* Conflicting Statement(s)<br>*[C.1.2]* Mismatched Notice Statement and Choice Implementation | *Consider statements made across the entire system (global perspective), as well as within each notice/choice, and determine whether there are any contradictions that may need to be resolved. This could include conflicting statements as well as mismatches between statements made in some notices and related choices presented to users.* |
| *[C.2]* Inconsistent Terminology | *Consider statements made across the entire system (global perspective), as well as within each notice/choice, and look for possible inconsistencies in terminology (e.g., a notice using one term and a corresponding choice using another term to refer to the same concept).* |
| *[C.3]* Difficult to Understand<br>*[C.3.1]* Unclear Terms/Statements<br>*[C.3.2]* Use of Legal or Technical Jargon<br>*[C.3.3]* Use of Complex Language | *Consider each context and each notice/choice, as implemented/designed for that context, and determine whether it includes terms or statements that are unclear, overly technical, or language that is overly complex.* |
| *[C.4]* Consequences not adequately explained | *Consider each context and each notice/choice and* |
| | *determine whether it sufficiently explains the implications associated with the data practices it discusses, as well as the practical effects if a user chooses to allow or restrict these practices.* |
| *[C.5*]* Inadequate Feedback | *Consider each context and each choice available in that context, and ensure that the user is given adequate information to determine whether a privacy setting has been successfully updated after they submit their choice, and what option is currently active (including in situations where the user has not modified the initial default).* |
| *[C.6*]* Confusing Buttons/Toggles/Checkboxes | *For each context and each choice in that context, consider each individual button/toggle/checkbox and verify that it is intuitive and easy to use.* |

| **APPROPRIATE CHOICES** | |
| --- | --- |
| **Threat Names** | **Process & Top-Level Questions** |
| *[AC.1*]* Limited Choice | *Consider each context and each choice and ask whether options users are likely to want in that context are actually available. This includes looking at the granularity of available options.* |
| *[AC.2*]* Excessive or Redundant Choice Options | *Consider each context and each choice in that context and ask whether each choice and each choice option is actually useful in that context. This includes looking at the granularity of available options and the effort required to exercise them.* |
| *[AC.3*]* Difficult to Modify Previous Choices | *Consider each context and each choice in that context and make sure that the user can easily modify any selection they have made.* |

| **MANIPULATIVE ELEMENTS** | |
| --- | --- |
| **Threat Names** | **Process & Top-Level Questions** |
| *[ME.1]* Manipulative Statements | *Consider each context and each notice/choice in that context, and ask whether it uses subtle language to steer users toward less privacy-protective actions.* |
| *[ME.2]* Visually Manipulative Design | *Consider each context and each notice/choice in that context, and ask whether it contains visual design patterns that guide users to make less privacy-protective choices.* |
| *[ME.3*]* Asymmetric Effort Required for Different Privacy Protection Levels | *Consider each context and each choice in that context, and check whether it requires users to take more steps for more privacy-protective actions than for less privacy-protective actions - with the likely effect of manipulating the user's decisions.* |
| *[ME.4*]* Non-Privacy Protective Defaults | *Consider each context and each choice in that context and check whether defaults are privacy protective.* |
| *[ME.5*]* Unexpected Choice Alteration | *Consider each context and each choice in that context, and determine whether selecting some options might unexpectedly change other choices without the user’s awareness or consent.* |

**Figure 4**. **UsersFirst Threat Taxonomy Table**: Taxonomy of User-Oriented Threats in Privacy Notices and Choices. Threats that **only apply to choice interfaces are marked with an asterisk (*) right after their acronym.** Definitions of each threat category along with questions one needs to ask to determine whether a given threat applies are further discussed here.

## 4.2 Threat Analysis Documentation

The output of the Threat Analysis is a collection of tables, namely a table for each notice and choice to be analyzed. For each notice/choice, the corresponding table documents the analysis that was conducted, looking at whether each threat in the taxonomy possibly applies to that specific notice/choice in each relevant context. An example illustrating a portion of such a table for a CCPA Opt-Out in the context of a chain of stores that collects personally identifiable data about the particular aisles in which a user spends time when visiting a store and sells this data to data brokers for marketing and advertising purposes is shown in Figure 5. The store discloses its practice in its privacy policy and has a visible CCPA Opt-Out button on its website. It also has an app that allows users to opt out of tracking on their phones, but does not have any signage as customers are about to enter the store. The analyst further determines through a focus group study that customers do not expect such data to be collected and to be sold to data brokers. Accordingly, the analyst recommends using notifications on the mobile app to alert people of the practice before they enter a store and also recommends converting the opt-out into an opt-in - consumers in the focus group made it clear that they did not think that relying on an opt-out for a practice they did not expect was fair. In addition to relying on the mobile app, which not all customers have or with which not all customers are willing to share their location, the analyst further recommends the introduction of prominent signage along with a QR code that enables people to opt out either through the browser on their phone or by downloading the app. The table in Figure 5 illustrates how this analysis is recorded in a *Threat & Mitigation Strategies* table.

| **Specific Notice/Choice: CCPA Opt-Out** | | | |
| --- | --- | --- | --- |
| **Threat Type** | **Context** | **Analysis Summary** | **Identified Mitigation** |
| Discovery and Use [DU] | Portal | The web portal has a prominent CCPA opt-out on its home page. When clicked it offers clear details to portal users. The opt-out is easy to use. Users can easily and unambiguously determine whether they are already opted out or whether their request to opt-out requires additional supporting information. This falls under both [DU.1] and [DU.2], the latter because people should be notified before the store starts collecting this information and selling it to data brokers. | None needed |
| Comprehension [C] | Portal | The opt-out language is clear and unambiguous. The Opt-Out label is accompanied by text that reads “opt out of the sale of my data”. The opt-out landing page also uses clear and simple language | None needed |
| Appropriate Choices [AC] | Portal | Through a focus group with customers it was determined that they did not expect this type of data to be collected and shared with data brokers. They collectively indicated that an opt-out did not seem sufficient and that they would feel a lot more comfortable if, instead of an opt-out, users were given an opt-in before this data is shared with brokers. In addition, for people under 16, an opt-in is already required under CCPA. This analysis specifically pertains to [AC.1] (limited choice) | Replace opt-out with an opt-in. |
| Manipulative Elements [ME] | Portal | The language used in the opt-out was deemed clear and non-manipulative by the focus group | None |
| Discovery and Use [DU] | At a store location | There is no signage and no other form of notification to let people know about the store’s data practice and to also let them know they can opt out of that practice | Need to introduce prominent signage along with a QR code that enables customers to exercise their choice - either through the browser on their phone or the chain’s mobile app. |
| Comprehension [C] | At a store location | Not applicable, given that there is no visible notice or choice in this context | None needed |
| Appropriate Choices [AC] | At a store location | Through a focus group with customers it was determined that they did not expect this type of data to be collected and shared with data brokers. They collectively indicated that an opt-out did not seem sufficient and that they would feel a lot more comfortable if, instead of an opt-out, users were given an opt-in before this data is shared with brokers. In addition, for people under 16, an opt-in is already required under CCPA. This analysis specifically pertains to [AC.1] (limited choice) | Replace opt-out with an opt-in. |
| Manipulative Elements [ME] | At a store location | Not applicable, given that there is no visible notice or choice in this context | None |

**Figure 5.** Table of Identified Threats and Mitigation Strategies, including documentation supporting the analysis (e.g., threats determined not to be present as well as threats determined to be present in different contexts). For the sake of simplicity the table here was filled according to top-level threat categories. In some instances, it makes sense to use a table with finer entries, namely entries for each subcategory of threats. Analysts are free to choose what they feel works best for their documentation.

## 4.3 Implementation Considerations

In theory, meticulous identification of each threat would require recruiting existing or prospective users and possibly running think aloud protocols, at least to cover unusual contexts and usage scenarios. A somewhat less burdensome approach, which can also yield useful insights, involves conducting surveys, interviews and focus groups. Organizations with particularly limited resources may rely exclusively on analysts (e.g., privacy engineers with a UX background, product designers). Such an approach might be sufficient when considering well understood usage scenarios and contexts. If the product or service already exists and has an existing user base, such an analysis can easily be supplemented with user data. This could include the analysis of logs (e.g., data showing that users struggle to engage with some notices or choices) and looking at product review data. Articles in the press and public comments on social media platforms mentioning the product/service are sources of information that should also be considered. If an organization is unsure about its determination it should seriously consider conducting surveys, interviews, focus group and/or running some think-aloud protocols for particularly critical notices and choices and relevant contexts.

# Acknowledgements

The researchers gratefully acknowledge the support of the Digital Transformation and Innovation Center at Carnegie Mellon University sponsored by PwC.

# Appendix A. The *UsersFirst* Privacy Notice and Choice Threat Taxonomy

Version 1.1 - Last Updated November 21, 2025

The UsersFirst Threat taxonomy is a classification of **user-oriented threats** in privacy notices and choices, namely **a taxonomy of shortcomings that may impact the ability of people for whom these notices and choices are intended to effectively benefit from them**. This taxonomy, which is part of the UsersFirst Privacy Threat Modeling Framework[1], is organized around 4 top-level categories, each with a number of sub-categories. The 4 top-level categories are:

1. **Discovery and Use (DU.x) Threats**: Threats related to difficulty in discovering and/or using specific privacy notices and choices.
2. **Comprehension (C.x) Threats**: Threats related to difficulty in understanding privacy notices and choices.
3. **Appropriate Choices (AC.x) Threats**: Threats related to lack of privacy choice mechanisms that comply with legal regulations and match user expectations.
4. **Manipulative Elements (ME.x) Threats:** Manipulative elements in the design and/or presentation of notices and choices such as manipulative statements, manipulative choice architecture, manipulative color scheme, etc.

Each top-level category along with its subcategories of threats is summarized in the tables below. The right-most column also summarizes the key question(s) that should be answered to determine whether the threat applies. The reader will notice two different types of questions or processes, depending on the type of threat being considered:

1. For many threats, it is sufficient to answer questions as they pertain to a particular notice or choice in the particular context where that notice or choice should be made available to some users. The analyst should keep in mind that the same notice or choice may need to be made available differently in different contexts and/or for different users (e.g., a CCPA opt-out notice may need to be available in a mobile app and also on a website, depending on the particular users and contexts being considered). It should be noted that designing for accessibility requires also thinking about users with disabilities who may not be able to take advantage of the same interfaces as other users.
2. Some threats give rise to questions that require taking a more global view (e.g., threats related to inconsistent terminology or contradictory statements). Those threats may be more difficult to spot, as they require comparing statements and terminology used in different interface elements and/or different contexts.

[1] A description of the *UsersFirst* Privacy Threat Modeling Framework is available at: https://www.usersfirst.io/framework

Below the tables, a more detailed definition is provided for each threat category and each threat subcategory. Each threat subcategory is accompanied by one or more question(s) an analyst needs to answer to determine whether the corresponding threat applies.

*Note:* In the tables below, threat categories and subcategories that only apply to Privacy Choices are marked with an asterisk (*). The reader can click any underlined header/label in the table to access the definition of the corresponding threat (sub)category and the one or more questions an analyst should answer to determine whether the threat applies.

| **DISCOVERY AND USE** | |
| --- | --- |
| **Threat Names** | **Process & Top-Level Questions** |
| *[DU.1]* Nonexistent or Difficult to Locate or Access<br>*[DU.1.1]* Nonexistent notice/choice<br>*[DU.1.2]* Notice/choice difficult to locate<br>*[DU.1.3]* Notice/choice difficult to access - ineffective interaction channel | *Consider each context and each notice and choice relevant to that context. Is that notice/choice present and easy to locate/access?* |
| *[DU.2]* Ineffective Timing | *Consider each context and each notice and choice relevant to that context. Will the user be given access/be exposed to the notice or choice in time to effectively benefit from it?* |
| *[DU.3]* Scattered Presentation<br>*[DU.3.1]* Lack of Centralized Management<br>*[DU.3.2]* Decoupled Notice and Choice | *For contexts where multiple interfaces are required for effective privacy management, is there a centralized dashboard to review key privacy notices and access privacy choices? Are notices of data practices located near/next to available choices related to these practices (e.g., choice to restrict a given data practice)? Detection of this threat requires taking a global perspective (i.e., it typically requires considering multiple notices and choices or combinations of related notices and choices).* |
| *[DU.4]* Poor Organization, Formatting, or Presentation<br>*[DU.4.1]* Lengthy Text that Lacks Structure or Effective Navigation Aids<br>*[DU.4.2]* Too Much Effort to Access Necessary Information | *Consider each context and each notice and choice relevant to that context. Are relevant notices and choices easy to identify? Do users need to navigate through multiple levels of redirection? Are notices and choices poorly formatted or rendered ineffective due to distracting presentation elements (e.g., distracting visual or audio elements)?* |
| *[DU.4.3]* Poorly Formatted Notices and Choices<br>*[DU.4.4]* Distracting Presentation Elements | |
| *[DU.5]* Dysfunctional components (links, buttons, switches, etc.) | *Consider each context and each notice/choice, as implemented/designed, and check whether it functions as intended.* |

| **COMPREHENSION** | |
|---|---|
| **Threat Names** | **Process & Top-Level Questions** |
| *[C.1]* Contradictory Statement(s) or Implementation(s)<br>*[C.1.1]* Conflicting Statement(s)<br>*[C.1.2]* Mismatched Notice Statement and Choice Implementation | *Consider statements made across the entire system (global perspective), as well as within each notice/choice, and determine whether there are any contradictions that may need to be resolved. This could include conflicting statements as well as mismatches between statements made in some notices and related choices presented to users.* |
| *[C.2]* Inconsistent Terminology | *Consider statements made across the entire system (global perspective), as well as within each notice/choice, and look for possible inconsistencies in terminology (e.g., a notice using one term and a corresponding choice using another term to refer to the same concept).* |
| *[C.3]* Difficult to Understand<br>*[C.3.1]* Unclear Terms/Statements<br>*[C.3.2]* Use of Legal or Technical Jargon<br>*[C.3.3]* Use of Complex Language | *Consider each context and each notice/choice, as implemented/designed for that context, and determine whether it includes terms or statements that are unclear, overly technical, or language that is overly complex.* |
| *[C.4]* Consequences not adequately explained | *Consider each context and each notice/choice and determine whether it sufficiently explains the implications associated with the data practices it discusses, as well as the practical effects if a user chooses to allow or restrict these practices.* |
| *[C.5*]* Inadequate Feedback | *Consider each context and each choice available in that context, and ensure that the user is given adequate information to determine whether a privacy setting has been successfully updated after they submit their choice, and what option is currently active* |
| | *(including in situations where the user has not modified the initial default).* |
| *[C.6*]* Confusing Buttons/Toggles/Checkboxes | *For each context and each choice in that context, consider each individual button/toggle/checkbox and verify that it is intuitive and easy to use.* |

| **APPROPRIATE CHOICES** | |
|---|---|
| **Threat Names** | **Process & Top-Level Questions** |
| *[AC.1*]* Limited Choice | *Consider each context and each choice and ask whether options users are likely to want in that context are actually available. This includes looking at the granularity of available options.* |
| *[AC.2*]* Excessive or Redundant Choice Options | *Consider each context and each choice in that context and ask whether each choice and each choice option is actually useful in that context. This includes looking at the granularity of available options and the effort required to exercise them.* |
| *[AC.3*]* Difficult to Modify Previous Choices | *Consider each context and each choice in that context and make sure that the user can easily modify any selection they have made.* |

| **MANIPULATIVE ELEMENTS** | |
|---|---|
| **Threat Names** | **Process & Top-Level Questions** |
| *[ME.1]* Manipulative Statements | *Consider each context and each notice/choice in that context, and ask whether it uses subtle language to steer users toward less privacy-protective actions.* |
| *[ME.2]* Visually Manipulative Design | *Consider each context and each notice/choice in that context, and ask whether it contains visual design patterns that guide users to make less privacy-protective choices.* |
| *[ME.3*]* Asymmetric Effort Required for Different Privacy Protection Levels | *Consider each context and each choice in that context, and check whether it requires users to take more steps for more privacy-protective actions than for less privacy-protective actions - with the likely effect of* |
| | *manipulating the user's decisions.* |
| *[ME.4*]* Non-Privacy Protective Defaults | *Consider each context and each choice in that context and check whether defaults are privacy protective.* |
| *[ME.5*]* Unexpected Choice Alteration | *Consider each context and each choice in that context, and determine whether selecting some options might unexpectedly change other choices without the user’s awareness or consent.* |

## Discovery and Use (DU.x)

Threats in this category arise when privacy notices and choices are difficult to find or use.

### [DU.1] Nonexistent or Difficult to Locate or Access

#### [DU.1.1] Nonexistent Notice/Choice

**Definition:**

- Missing privacy notice or choice in a context where it should be present. Contexts where a notice or choice should be present are determined based on considerations that may include regulatory requirements (e.g., cookie consent banners) as well as results of user studies (e.g., focus group showing that users expect to be notified about a given practice in a given context or given a choice to accept or reject a given practice).

**Evaluation Questions:**

- Given a particular notice or choice and a particular user (e.g., user under a certain age) and a context within which this user should be able to access the notice or choice, is the notice or choice available and readily accessible?

**Examples:**

- **Existent**
  - A CCPA opt-out choice that should be accessible to users of a website is indeed available on that website.
- **Nonexistent**
  - The same CCPA opt-out choice is absent on the organization’s website or parental/guardian consent is not available for users under the age of 13.

#### [DU.1.2] Notice/Choice Difficult to Locate

**Definition:**

- A privacy notice or choice that should be readily noticeable to some users in a given context is unlikely to be noticed by these users and/or difficult to locate in this particular context. As a result, these users are unlikely to be aware of the notice or choice and will not benefit from it in that context.

**Evaluation Question:**

- Is the particular notice or choice easy to notice and locate by users in this particular context?

**Examples:**

- **Easy to locate**
  - A CCPA opt-out choice that should be accessible to users of a website is indeed prominently placed on the website’s homepage and uses the CCPA opt-out logo to let users know about its presence. An analyst might be able to determine that the choice is placed sufficiently prominently. In case of doubt, the analyst could also evaluate the interface with a representative set of users and see whether they are able to locate the choice.
- **Difficult to locate**
  - A CCPA opt-out choice that should be accessible to users of a website is available but it is buried deep in the text of the website’s privacy notice and unlikely to be found by users of the website.
  - A CCPA opt-out choice is made available through a QR code that links to a privacy notice (Figure A.1). The QR code and its text are posted at the entrance of a store that sells information it collects about people who visit the store. The text next to the QR code is written in tiny characters and does not mention the opt-out choice. The QR code and its text are posted at knee height next to just one of several entrances to the store. Users (in this case shoppers who visit the store) are unlikely to see the notice, let alone realize that it links to a CCPA opt-out choice.

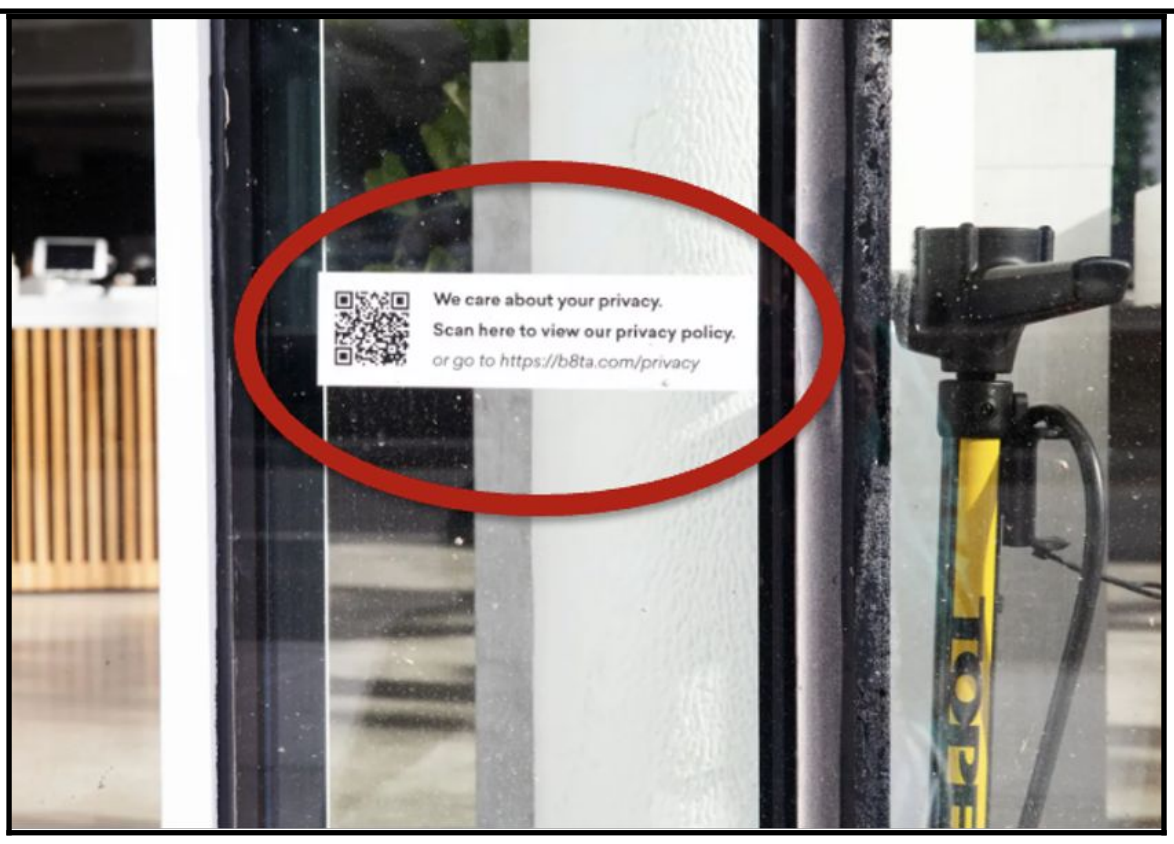

**Figure A.1.** DU.1.2: A QR code links to a privacy policy, which includes a CCPA opt-out. Actual notice seen in San Francisco.

  - A mobile app puts privacy controls in a settings tab under “General” instead of using a more intuitive label such as “Privacy Controls” or “Data Controls.”

### [DU.1.3] Difficult to Access - Ineffective Channel

**Definition:**

- Privacy notices or choices delivered through a channel (e.g. website, mobile app, button or light indicator on a smart speaker) that is neither the primary channel for users to interact with the system/service nor a reasonably convenient alternate channel.

**Evaluation Questions and Considerations:**

- Given a notice or choice, a user and a context in which this user should be able to access the notice or choice, is the user able to readily access the notice or choice through at least one channel and are they able to do so without any undue burden?
- Answering this question requires thinking about the constraints under which the user is operating in this particular context. For instance, if the channel requires typing, is the user able to type in this particular context (e.g., a user pushing a shopping cart, a user operating in the dark)? If the channel requires voice interaction, is there background noise that might interfere with the user’s interaction?
- Users with disabilities may not be able to take advantage of default interaction channels and may require different channels.

**Examples:**

- **Effective**
  - A mobile app might have a privacy label summarizing key data practices, with the label not just easily accessible in the app store but also from within the app itself.
- **Ineffective**
  - A physical retail store informs customers of in-store Bluetooth tracking only through notices displayed through its app, and not through any in-store notices.
  - To exercise a CCPA opt out, a smart TV requires users to navigate through a webform that requires users to type lengthy text through a remote control, rather than allowing users to transfer the form to their mobile phone or computer.

### [DU.2] Ineffective Timing

**Definition:**

- Privacy notice or choice mechanisms are not made available at the time when users would most benefit from them.

**Evaluation Questions:**

- Is the notice or choice made available to users in a manner that gives them enough time to react and take action, if they so desire (e.g., disabling functionality that does not align with their privacy preferences, deciding whether to opt in or out of a given practice)?
- Is the notice or choice made available to users in a manner that appears at the appropriate time to ensure that users can obtain sufficient information, give consent, or configure the relevant privacy controls **before any data is collected**?

**Examples:**

- **Effective**
  - A mobile app cannot collect the user’s location data before the user approves the use of location services from the device permission prompt.
  - In an opt-out regime, an effective notice would be one that conspicuously makes it clear

to users that they can opt-out of the collection of their location data before the collection of their data has actually started, with this notice presented together with a choice mechanism that enables users to readily opt out.
    - Privacy notices reminding people of surveillance are placed outside the monitored areas and at the entrances, so as to alert people before the monitoring actually takes place. These notices should be clear and easily recognizable from a distance, ensuring that people have enough time to decide whether to enter the monitored area.
- **Ineffective**
    - An opt-in choice to consent to the sale of one’s location data by a mobile app is made available to users only after their location data has already been collected and sold.
    - An opt-out choice for the same data practice not being easily discoverable until after the user’s data has been collected and shared.
    - An overwhelming onboarding process for an IoT device where users are provided with so much information about the device and asked to configure so many settings that they are fatigued by the time they reach any privacy notices or choices.

## [DU.3] Scattered Presentation

### [DU.3.1] Lack of Centralized Management

**Definition:**

- For contexts where multiple privacy notice and choice interfaces are required for effective privacy management, there is no centralized location (i.e., a privacy dashboard) where users can access and manage all relevant information and controls.

**Evaluation Questions:**

- Does the user **need to visit multiple locations** to access information on data practices or submit their privacy preferences for a specific system/service?
- Does the separation of privacy notices and choices impede the user’s understanding of the data handling practices of the system or their available privacy options?

**Examples:**

- **Effective**
    - A mobile application implements a centralized interface that presents all privacy-related content (either directly or through clearly labeled links) related to its different data collection and use practices, including privacy notices and choices mechanisms.
    - A website places available privacy choices on a single page linked through the “Your Privacy Choices” link available in the footer of the page (Figure A.2).

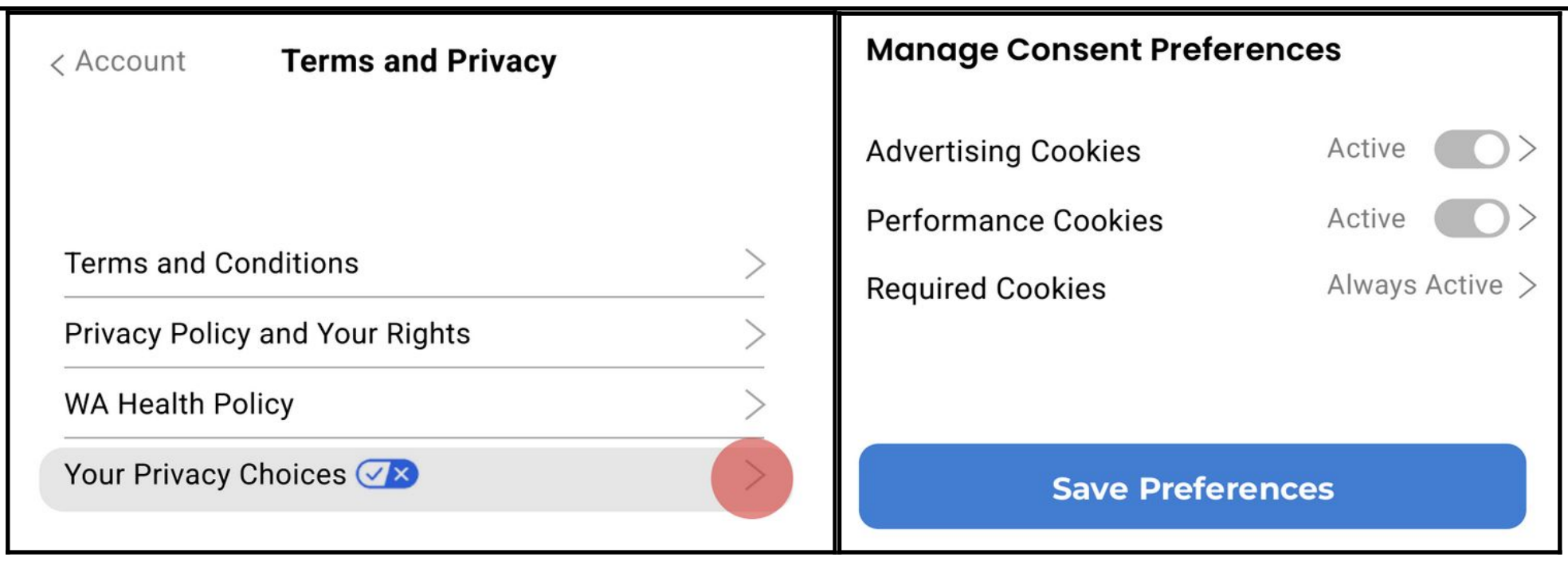

**Figure A.2.** DU.3.1**:** “Your Privacy Choices” link directs to a page “Manage Consent Preferences”, where users can adjust and “save preferences” for different forms of cookie consent.

- **Ineffective**
  - The website incorporates a privacy notice page, multiple privacy policy pages, and extra pages detailing state privacy laws in a scattered and disconnected manner.
  - The website places choices related to targeted advertising, sale of personal information, and data deletion on different pages of the website and users must find these individual pages within their account settings to discover that these choices are available to them.

### [DU.3.2] Decoupled Notice & Choice

**Definition:**

- Privacy notices presented to users without direct, convenient, or assisted access to associated privacy choice mechanisms.

**Evaluation Questions:**

- **Notice-Choice Alignment**: Are users presented with a set of corresponding choices with each notice of data practices that users should be able to configure?
- **Choice Accessibility from Notice**: Are choices easy to find from the corresponding sections in the notice? For example, are choice interfaces embedded within the notice or are there direct links users can click on in the notice that can successfully lead them to corresponding choices?

**Examples:**

- **Effective**

- The Privacy Notice informs users of different data handling practices and provides associated privacy choice mechanisms through clearly labeled links (Figure A.3).

**What Choices Do I Have?**

If you have any questions as to how we collect and use your personal information, please contact our Customer Service. Many of our XXX Services also include settings that provide you with options as to how your information is being used.

- As described above, you can choose not to provide certain information, but then you might not be able to take advantage of many of the XXX Services.
- You can add or update certain information on pages such as those referenced in What Information Can I Access?. When you update information, we usually keep a copy of the prior version for our records.
- If you do not want to receive email or other communications from us, please adjust your Customer Communication Preferences. If you don't want to receive in-app notifications from us, please adjust your notification settings in the app or device.
- You may adjust your personalized advertising preferences by visiting Your Ads Privacy Choices.
- The Help feature on most browsers and devices will tell you how to prevent your browser or device from accepting new cookies or other identifiers, how to have the browser notify you when you receive a new cookie, or how to block cookies altogether. Because cookies and identifiers allow you to take advantage of some essential features of XXX Services, we recommend that you leave them turned on. For instance, if you block or otherwise reject our cookies, you will not be able to add items to your Shopping Cart, proceed to Checkout, or use any Services that require you to Sign in. For more information about cookies and other identifiers, see our Cookies Notice.

**Figure A.3.** DU.3.2: Privacy Notice with links to other pages including “What Information Can I Access?”, “Your Ads Privacy Choices”, and “Cookies Notice”.

- **Ineffective**
    - A privacy notice for a location-based service is delivered to users when the service first requests location from the user’s device; however, the notice does not include links to associated privacy choices such as disabling location history or changing the location sharing granularity (e.g. from exact location to city-level location).

## [DU.4] Poor Organization, Formatting, or Presentation

### [DU.4.1] Lengthy Text that Lacks Structure or Effective Navigation Aids

**Definition:**

- Privacy notices or choice mechanisms that contain unnecessarily lengthy descriptions, are poorly structured, and lack effective navigation aids.

**Evaluation Questions:**

- Do the privacy interfaces contain **large chunks of text** that make it difficult for users to extract useful information relating to particular data practices or to particular legal jurisdictions?
- Where appropriate, does the privacy interface layout use **clear headings, bullet points, table of contents, or other visual aids** to facilitate information retrieval?

**Examples:**

- **Effective**

- The Privacy Notice is formatted with headings, bullet points, and table of contents for users to extract specific information regarding particular data practices (Figure A.4).

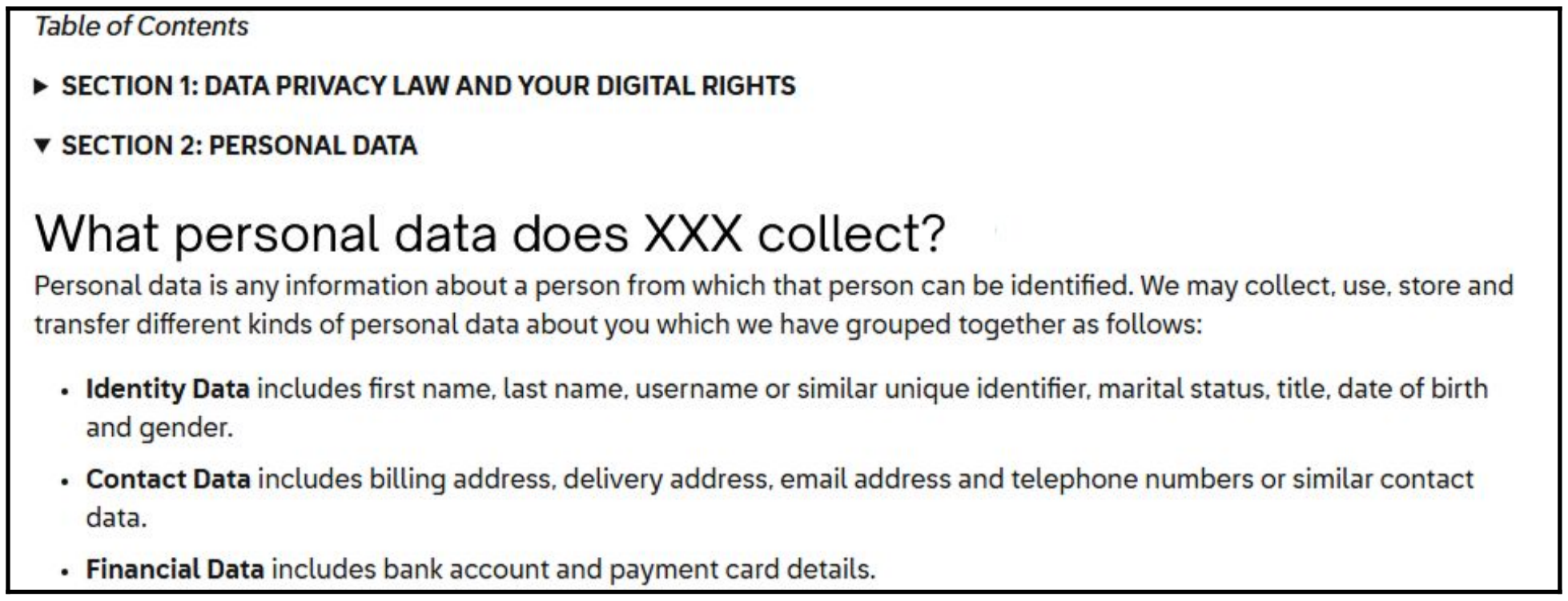

*Table of Contents*

▶ **SECTION 1: DATA PRIVACY LAW AND YOUR DIGITAL RIGHTS**

▼ **SECTION 2: PERSONAL DATA**

What personal data does XXX collect?

Personal data is any information about a person from which that person can be identified. We may collect, use, store and transfer different kinds of personal data about you which we have grouped together as follows:

- **Identity Data** includes first name, last name, username or similar unique identifier, marital status, title, date of birth and gender.
- **Contact Data** includes billing address, delivery address, email address and telephone numbers or similar contact data.
- **Financial Data** includes bank account and payment card details.

**Figure A.4**. DU.4.1: An example privacy policy with a table of contents and a section titled “Personal Data”. Under the section, there is the header “What personal data does XXX collect?” followed by bullet points and bolded text identifying types of personal data collected.

- **Ineffective**
    - A company’s privacy policy would take 1.5 hours to read at average reading speed, and does not contain a summary of the most relevant information.
    - The privacy policy of a website is 4 pages long without any headings, bullet points, or summaries.

### [DU.4.2] Too Much Effort to Access Necessary Information (links or layered policy)

**Definition:**

- Privacy notices and choice mechanisms that are difficult or time-consuming to navigate due to the need for users to follow multiple links, navigate through multiple layers, or expand multiple nodes.

**Evaluation Questions:**

- Are relevant notices and choices easy to identify?
- Does the privacy notice use collapsed layers to the degree that users are incapable of extracting useful information at a glance without expanding the hidden details?
- Does the service require users to go through an **unreasonable number of steps** (e.g., clicking link after link**)** to access a particular privacy choice?

**Examples:**

- **Ineffective**
    - The Privacy Notice requires users to click through multiple expand/collapse sections and follow several external links to access full information (Figure A.5).

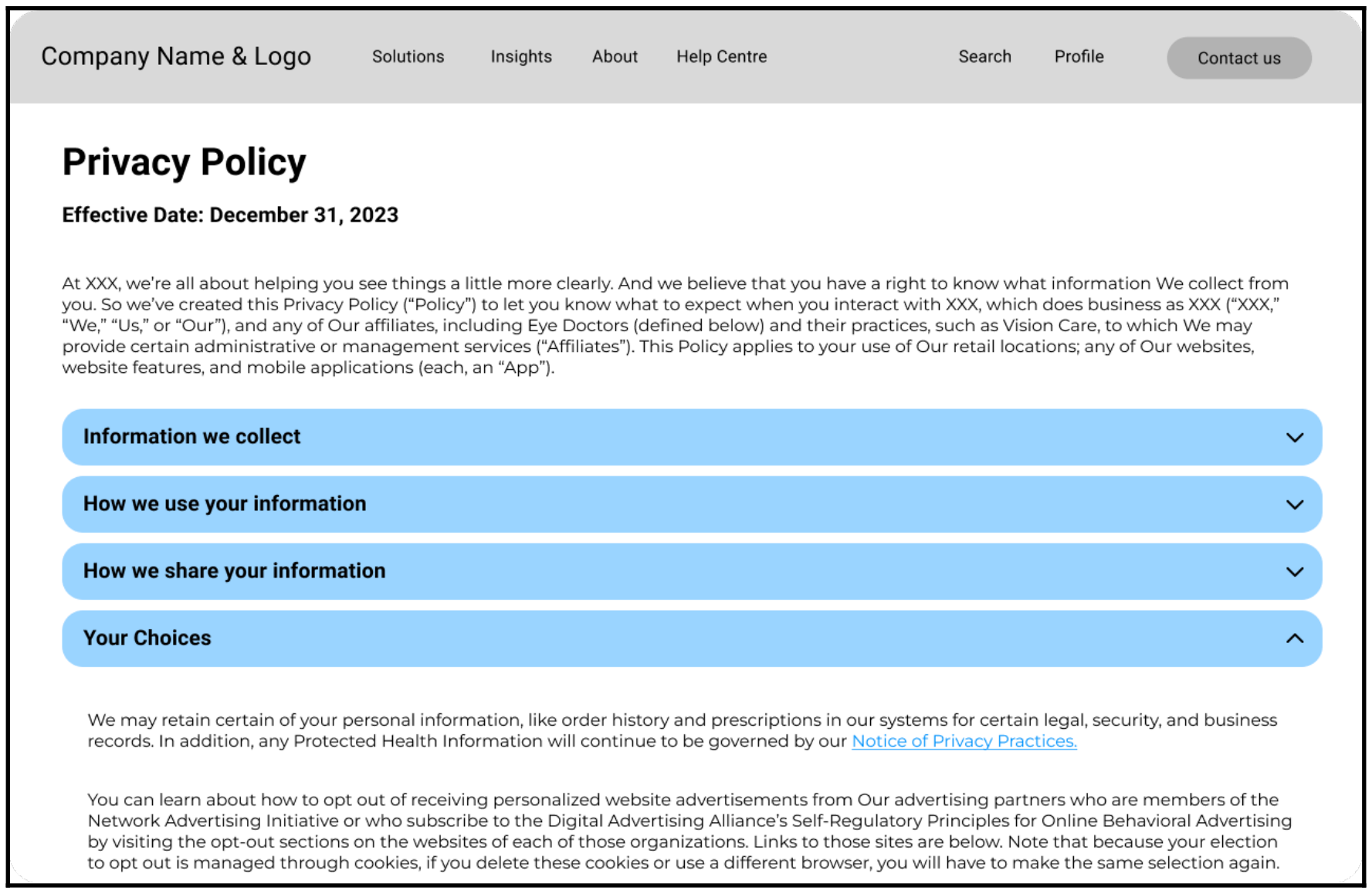

**Figure A.5**. DU.4.2: A privacy notice that hides text inside collapsible sections such as “Information we collect” and external links like “Notice of Privacy Practices”, requiring users to click open each one individually to read the full content.

### [DU.4.3] Poorly Formatted Notices or Choice Mechanisms

**Definition:**

- Privacy notices and choice interfaces that are difficult to read due to poor formatting.

**Evaluation Questions:**

- Is the **font size, style, and color scheme** easy to read?
- Is the privacy notice/choice optimized for **both desktop and mobile users** in terms of design and formatting?
- Does resizing or screen rotation preserve text alignment and readability?

**Examples:**

- **Ineffective**
  - The privacy policy includes a table, which can only be appropriately viewed on a desktop or laptop computer but is not formatted well to fit with the mobile screen (Figure A.6).

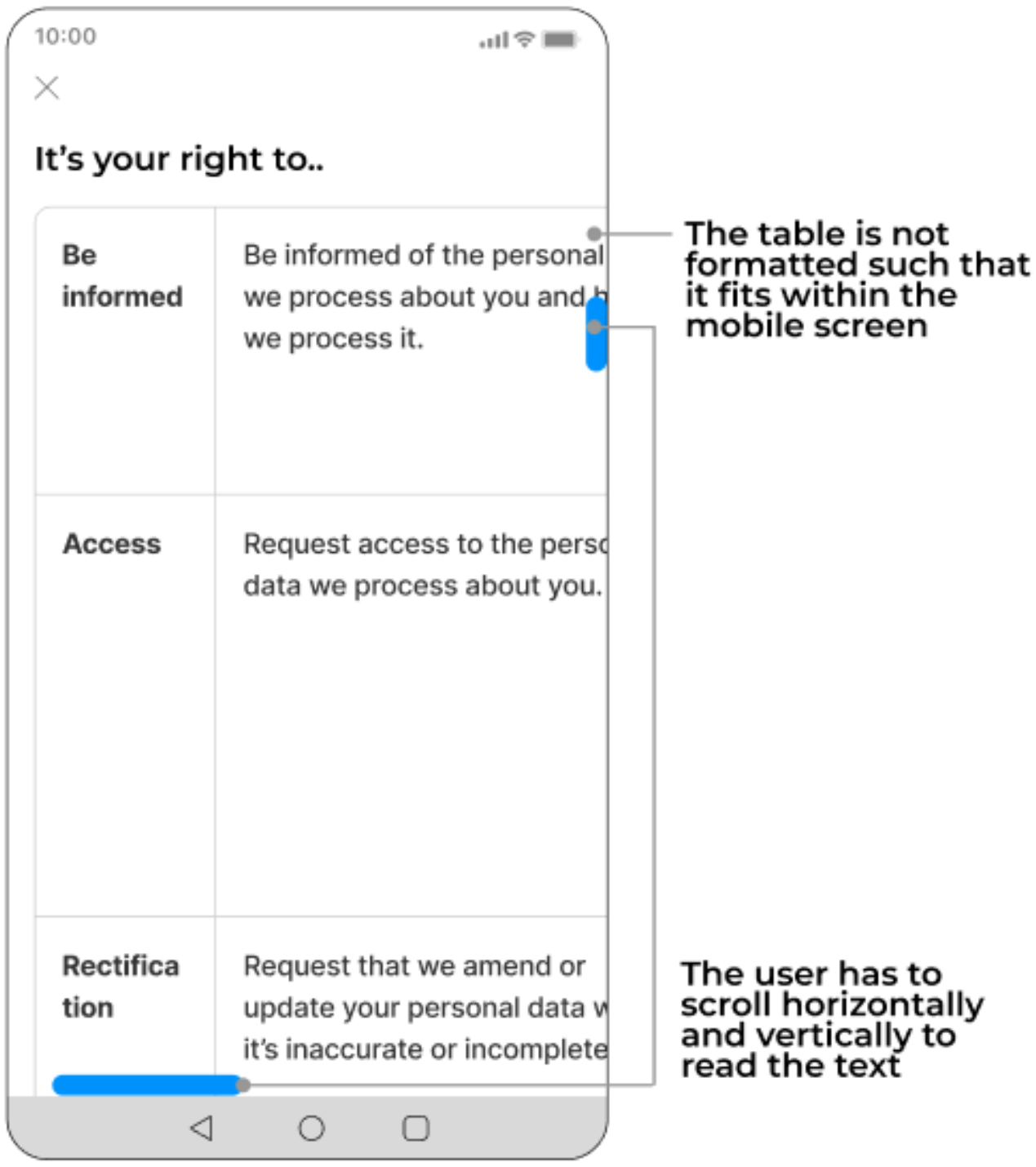

**Figure A.6**. DU.4.3: A privacy policy table that is not formatted for mobile screens, cutting off content and requiring users to scroll to read the text.

### [DU.4.4] Distracting Presentation Elements

**Definition:**

- Privacy notices and choice experiences that include visual or audio features that could reasonably distract users during the privacy decision-making process.

**Evaluation Questions:**

- Are users able to read privacy notices and make privacy choices without interruption to their user experience?
- Do transitions or overlays occur seamlessly when users interact with a privacy notice or choice?

**Examples:**

- **Ineffective**
  - A banner cookie consent interface that changes position on the screen until the user makes a consent decision.
  - A privacy policy page that includes a video that is automatically played when the user lands on the page.

### [DU.5] Dysfunctional Components (links, buttons, switches, etc.)

**Definition:**

- Privacy notices or choice mechanisms that include components that do not function as indicated.

**Evaluation Questions:**

- Do all components including links, buttons, and switches **work properly and serve their intended purposes**?
- Does changing a privacy control in one setting (e.g., web browser) change the same control for the associated user in a different setting (e.g. mobile app)?
- Do a user’s privacy choices persist appropriately across user sessions?

**Examples:**

- **Ineffective**
  - Clicking a provided link to a privacy choice in the privacy policy results in a 404 error.
  - The links inserted into the privacy policy text are unclickable.
  - The unsubscribe link in a marketing email is not functional.
  - Checkbox selections for a privacy choice reset after a page refresh even if a user presses “save my choices”.
  - Toggle switches in a choice interface appear to change state visually but are not actually implemented to change state in the backend.

## Comprehension (C.x)

Threats in this category relate to the comprehension of privacy notices and choice mechanisms.

### [C.1] Contradictory Statements or Implementations

#### [C.1.1] Conflicting Statements

**Definition:**

- Conflicting statements across privacy notice and choice mechanisms about the same data practice; this includes statements that users are likely to interpret as conflicting, even if both could be technically true. This category focuses on *written inconsistencies*, not discrepancies between stated and actual practices (see C.1.2).

**Evaluation Questions:**

- Does the privacy notice or choice mechanism include statements that might be **reasonably interpreted as contradictory** by a user?
- Do all statements across all privacy notices or choice descriptions appear consistent with regards to a certain data practice when read together?

**Examples:**

- **Ineffective**
  - The privacy notice states, “We do not collect personal data,” but elsewhere in the same document, it says, “We collect your email address to create your account.”
  - The consent interface indicates that the biometric data collected from users will be destroyed within one month, but the privacy policy says that such data will only be deleted if the user requests.

### [C.1.2] Mismatched Notice Statement and Choice Implementation

**Definition:**

- Statements in privacy notice or choice interfaces about available privacy choices do not match the actual functionality or behavior of the corresponding choice mechanisms.

**Evaluation Questions:**

- If a privacy notice indicates that there is a way for users to control certain data practices, are those controls actually available to users?
- Does a privacy control provided to users actually do what it is described to do?

**Examples:**

- **Ineffective**
  - Privacy notice statement: “Users are able to withdraw their consent to share their personal information.”
    - Actual practice: The website offers no option for users to withdraw their consent.
  - Privacy notice statement: “You do not have to consent to the sharing of your personal information in order to obtain access to the service.”
    - Actual practice: Users who do not click the consent button are not able to proceed with their order.
  - Privacy notice statement: “You can opt-out of email communications from us in our Privacy Preference Center.”
    - Actual practice: Some email communication choices are available in the Privacy Preference Center but choices related to emailed newsletters are provided only on a separate newsletter page of the website.

### [C.2] Inconsistent Terminology

**Definition:**

- The use of different or ambiguous terms to describe the same concept, data type, or privacy choice within or across the set of privacy notice and choice interfaces available. This inconsistency may cause user confusion about the meaning, scope, or applicability of a data practice or control.

**Evaluation Questions:**

- Do the privacy notice and choice interfaces exhibit inconsistency by **using different terms interchangeably** for the same concept or type of data?
- Do the privacy notice and choice mechanisms use inconsistent terminology that could lead a user to misinterpret the meaning, purpose, or scope of a data practice or user control?

**Examples:**

- **Ineffective**
  - A privacy notice describes a user’s available “opt-out” choices regarding service personalization; however, the privacy choice mechanism uses the term “deactivate” instead of “opt-out,” leading to potential confusion among users.
  - A service’s privacy notices and choice mechanisms refer to third-party data sharing

using different names (“data sharing,” “data disclosure,” “data partnerships,” etc.) without defining each term or including an explanation with regards to the connection between these concepts.

## [C.3] Difficult to Understand

### [C.3.1] Unclear Terms/Statements

**Definition:**

- Privacy notices and choice interfaces containing words, phrases, or statements that could lead to confusion, ambiguity, or multiple interpretations of the practices or choices being described.

**Evaluation Questions:**

- Are there **hedging words** in the privacy notice or choice interface (e.g., may, possible, could, etc.) that leave ambiguity about the practice being described?
- Do the terms used in the notices or choice interface have **multiple possible meanings** or **interpretations**?
- Does the notice and choice interface make it clear **to whom statements apply to** when discussing different parties involved with certain data practices, such as **third parties**?

**Examples:**

- **Ineffective**
  - A privacy choice mechanism offering an opt-out for third-party data sharing states that enabling the opt-out will ensure “unnecessary” third-party data sharing will be disabled, without clearly defining what “unnecessary” means.
  - Privacy notice statement: “*We do not **generally** disclose personal data as defined under the California “Shine the Light” law. To the extent that we share email addresses with third parties in connection with online marketing that **could be covered**, you may opt-out through your “Manage My Account” choices.”*
    - The word “generally” and the phrase “could be covered” introduce uncertainty about the applicability of these statements. The privacy policy doesn’t mention in what cases the personal data is disclosed, and when online marketing can be covered by the opt-out choice available.
  - Privacy notice statement: “Advertising and Marketing. We promote our brands and offerings by publishing advertising on our own Services and by placing ads on **third parties’ services**. We also provide advertising services for **third party advertisers**.”
    - The policy doesn’t provide any clarification on who these third parties are or what their relationship to the user might be.

### [C.3.2] Use of Legal or Technical Jargon

**Definition:**

- Privacy notices and choice interfaces that use jargon or acronyms that could make it challenging for the users to understand the content without providing informative and non-disruptive explanations. This includes both technical terms that require an expert level of knowledge and legal terms that may not be familiar to most people.

**Evaluation Questions:**

- Does the privacy notice and choice interface contain legal jargon or technical terms difficult for the affected user to understand?
- Are any terms or acronyms that the reader may be unfamiliar with **accompanied by appropriate definitions and explanations**?

**Examples:**

- **Ineffective**
  - Legal jargon
    - A user-facing GDPR consent notice states that “We may process your personal data where it is necessary for our **legitimate interests** in a way that might be expected as part of running the service.”
  - Technical jargon
    - A user-facing cookie consent interface includes the following default categories from a consent management platform without defining what they mean in the context of the website: Strictly Necessary, Performance, Functionality, and Advertising

### [C.3.3] Use of Complex Language

**Definition:**

- Privacy notices and choice interfaces that use language that may be challenging for the **user** to understand due to the use of long or complex sentence structures or uncommon words.

**Evaluation Questions:**

- Is the text in the notice or choice interface **clear and straightforward**?
- Are there sentence structures that are overly long or complex making it difficult for end-users to grasp the main idea?
- Is the **reading level** of the text in the privacy notice or choice interface appropriate for the typical user of the service? This may especially be relevant in the case of services targeted towards children and teens. Reading level can be assessed using online tools or tools built into word processors.

**Examples:**

- **Ineffective**
  - Text in a consent interface states: “Please be aware of the fact that should you elect to preclude us from acquiring your personal information, it may consequently preclude our ability to offer specific experiences, products, and services to you, thereby potentially compromising the personalization and efficacy of our offerings.”

## [C.4] Consequences Not Adequately Explained

**Definition:**

- The privacy implications of a user’s interactions with the system are not clearly explained to users in their presented context; users are not informed about the practical effects of a privacy choice.

**Evaluation Questions:**

- Are the effects of a user’s likely actions in their use of the system or particular privacy choice interface clearly articulated, such as what data will be collected, how it will be shared, or what functionalities will be affected?

**Examples:**

- **Effective:**
  - **An app permission prompt states “**By clicking Allow Location Access, we will use your location to show nearby stores and personalized offers. Your location data will not be shared with third parties. You can change this setting anytime.”
- **Ineffective**
  - The following statement appears in a consent interface in isolation, without an explanation or summary of the accompanying policy: “By clicking the AGREE button, you agree to the collection and use of information in accordance with our policy.”
  - A cookie banner with an “X” in the corner to dismiss the notice does not convey to users what, if any, cookies will be placed on their browser if the “X” is clicked.

### [C.5*] Inadequate Feedback

**Definition:**

- Privacy choice mechanisms that lack sufficient information in terms of whether a privacy setting has been successfully updated after a user submits their choice, or lack information regarding the currently active state of privacy settings (including in situations where the user has not modified the initial default).

**Evaluation Questions:**

- Does the system/service provide confirmation (via dialogues, icons, emails, or other notifications) **that the users’ privacy preferences** have been successfully updated upon a save or submit action?
- Does the system/service promptly offer this feedback in a transparent **and timely manner**?
- Can users readily **check the current state** of a particular privacy setting?

**Examples:**

- **Ineffective**
  - Users can fill out a form to ask that their data be deleted from a service, but there is no confirmation sent when the form is processed or a status within the account settings that indicates that the data has been deleted.
  - An IoT home doorbell device has a camera and microphone that can be turned on and off with a dedicated switch on the device but there is no visual indicator (such as a red light) that communicates to those nearby that those features have been disabled.

### [C.6*] Confusing Buttons/Toggles/Checkboxes

**Definition:**

- Choice mechanisms are presented in a confusing way, making it hard for a user to interpret what options are available to them, or to select the option that best matches their preferences.

**Evaluation Questions:**

- Are the options available in a given choice mechanism clear and easy to understand? Is the default value (if appropriate) clearly communicated?
- Are choice elements labeled appropriately? If there are colors associated with different states (e.g. blue for toggle on), is it clear to users what these different colors mean? Can users **easily understand** what the privacy choice will be set to upon clicking a button, toggle, or checkbox?

**Examples:**

- **Ineffective**
  - It is unclear if switching the “Targeted marketing” toggle to the on position the user is opting out of targeted marketing, or allowing targeted marketing since the states are unlabelled (Figure A.7).

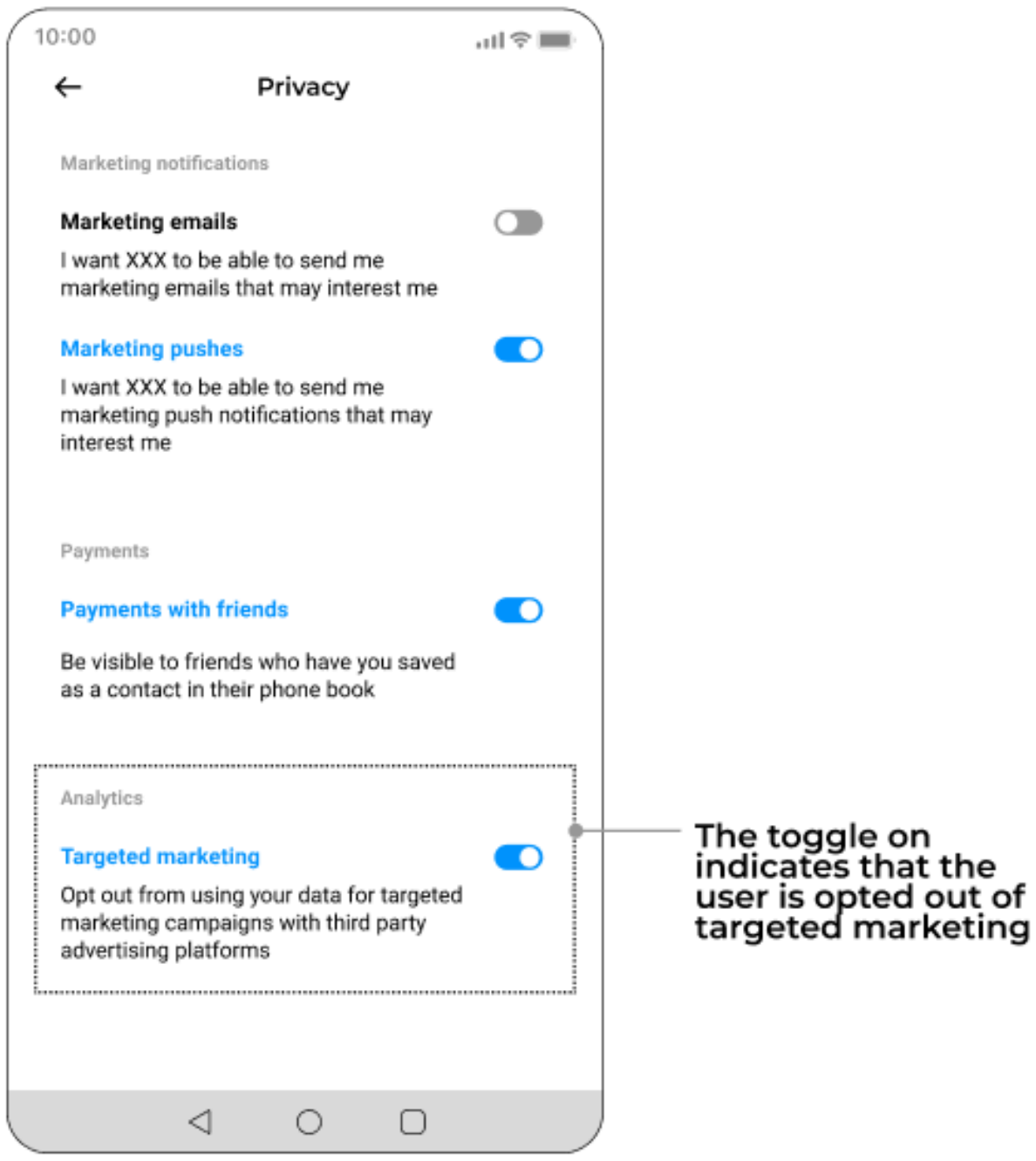

**Figure A.7**. C.6: A confusing toggle switch in privacy settings where it is unclear if "on" means the user is enabling targeted marketing or opting out of it.

## Appropriate Choices (AC.x)

Threats in this category are related to lack of appropriate privacy choice mechanisms that both comply with legal regulations and match user expectations.

## [AC.1*] Limited Choice

**Definition:**

- Privacy choice interfaces that fail to adequately provide options that users likely would want for that context. This includes looking at the granularity of available options.

**Evaluation Questions:**

- Are the choice options provided sufficient to cover a range of user privacy preferences?
- Are there meaningful privacy choices available to users that still allow use of the system?

**Examples:**

- **Effective:**
  - A mobile app prompts users to select the granularity of the GPS data that is used to enable location-based services.
- **Ineffective**
  - A website only offers users the ability to accept all cookies and no options to deny cookies that are not necessary to operate the website.
  - A social media website allows users to set the visibility of their posts to be either friends-only or public, but not customized audiences.

## [AC.2*] Excessive or Redundant Choice Options

**Definition:**

- Privacy choice interfaces that provide choices that are superfluous or redundant, or require too much effort for users to make effective decisions or exercise certain privacy rights. This includes looking at the granularity of available options and the effort required to exercise them.

**Evaluation Questions:**

- Does the system/service overwhelm users with **an excessive number of privacy choices** without a reasonable approach to simplify them (such as clicking a “select all” to select a bundle of choice options)?
- Does the system/service force users to **fill in an excessive number of elements/forms/requirements,** potentially discouraging users from exercising their choice?
- Are there potentially overlapping or redundant choice options, or privacy choices that are not actually that useful for a particular context?

**Examples:**

- **Ineffective**
  - An online shopping platform provides users with the following privacy options:
    - "Allow personalized product recommendations."
    - "Enable suggestions based on your browsing history."
    - "Receive tailored product suggestions."

    which all relate to the same type of data collection.

- An online form to request data deletion and exercise other privacy rights for a major news platform requires users to fill in or interact with 42 form elements, including checkboxes corresponding to the 13 disparate services provided by the news entity (without a way to select all).

### [AC.3*] Difficult to Modify Previous Choices

**Definition:**

- Privacy choice mechanisms that make it difficult or impossible for users to modify their choices after submitting the choice to the system.

**Evaluation Questions:**

- Does the system/service **allow users to modify a privacy preference** or **withdraw consent** after submission?
- Are the mechanisms that allow users to modify their initial privacy choices usable (i.e., do not present other threats identified in the UsersFirst Threat Taxonomy)?

**Examples**:

- **Ineffective**
    - A user when accessing a website chooses to “allow all” cookies, but when they want to change their cookie settings they are unable to find a cookie consent interface which would only reappear if the user cleared the cookies from their browser.
    - When a user installs a mobile application and uses the service for the first time, they are provided with the app’s privacy policy and configure privacy preferences related to personalization. However, when they open the app again, there is no interface available (e.g. a “Preferences Center”) where they can change this setting.

## Manipulative Elements (ME.x)

Threats in this category involve manipulative elements in privacy notice and choice interfaces which could impact a user’s privacy decision-making. This incorporates the use of deceptive/dark patterns which may steer users into taking an action that is not in their best interest.

### [ME.1] Manipulative Statements

**Definition:**

- Privacy notices and choice interfaces that use subtle language to steer users toward less privacy-protective actions.

**Evaluation Questions:**

- Do the privacy notices and choice mechanisms **associate less privacy-protective actions with positive outcomes,** such as improved user experience, benefits for other users or society, or other desirable results?

- Do the privacy notices and choice mechanisms **associate more privacy-protective actions with negative outcomes**, such as reduced functionality, poor user experience, or missing out on benefits?
- Do any statements evoke negative emotions, such as guilt, to steer users towards less privacy-protective actions?

**Examples:**

- **Ineffective**
  - During the unsubscribe process for an online newsletter, a user confirms their email address and presses a button labelled as “I want to be a more uninformed version of myself” to submit the unsubscribe request (Figure A.8).

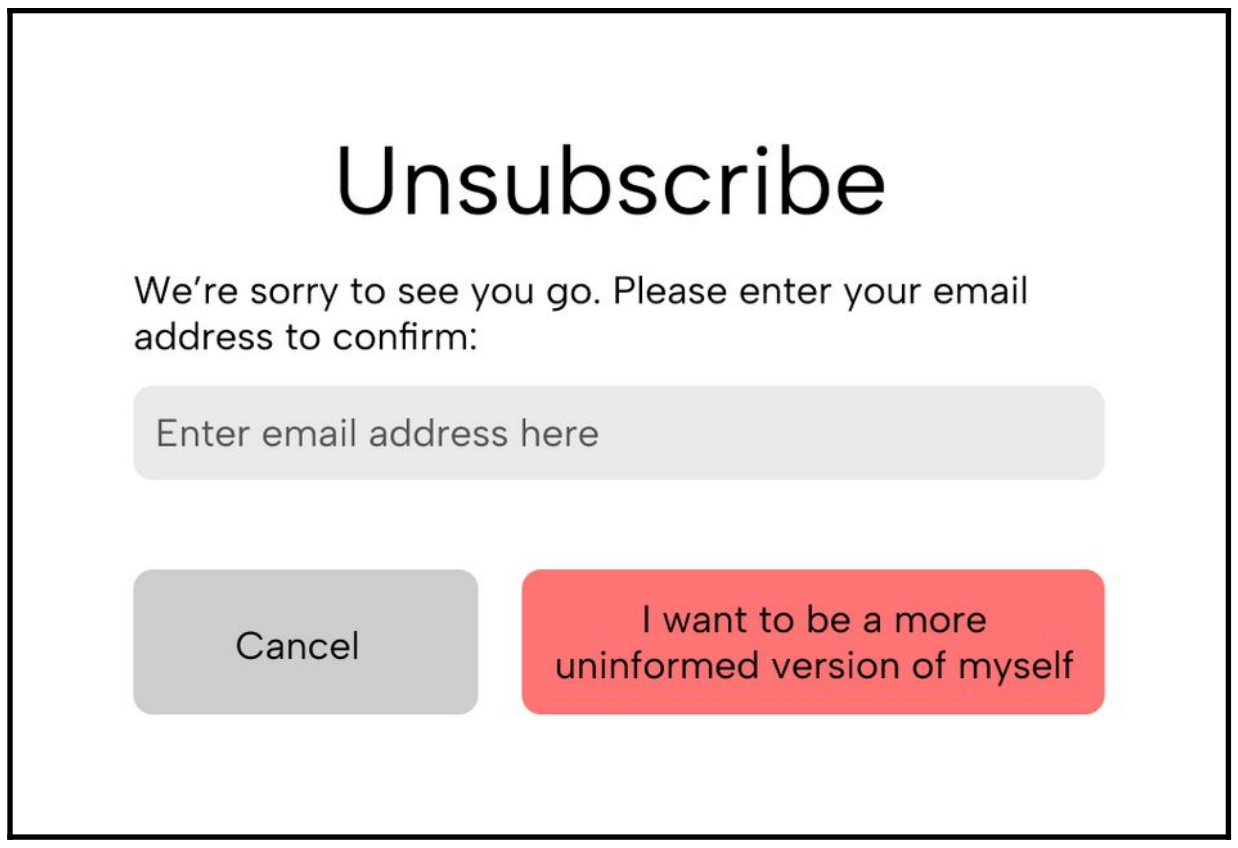

**Figure A.8**. ME.1: An unsubscribe interface requiring the user to select a button labeled "I want to be a more uninformed version of myself" in order to opt out.

  - An interface for opting into interest-based advertising has the options “Allow” and “No, I want boring ads”.

## [ME.2] Visually Manipulative Design

**Definition:**

- Visual design patterns that guide users to make less privacy-protective choices (e.g., through the selection of colors, fonts, or layouts).

**Evaluation Questions:**

- Does the visual representation subtly **encourage users** to **select a less privacy-protective option**?
- Are privacy-protective options (e.g., “reject” or “learn more”) visually deemphasized or made less accessible compared to the “accept” or “agree” options which enable data processing?

**Examples:**

- **Ineffective**
  - The “Accept” button on the cookie notice is highlighted in blue and encourages users to accept the use of cookies. Meanwhile, it is unclear if the “Learn more” option is clickable or not, and users may ignore this option (Figure A.9).

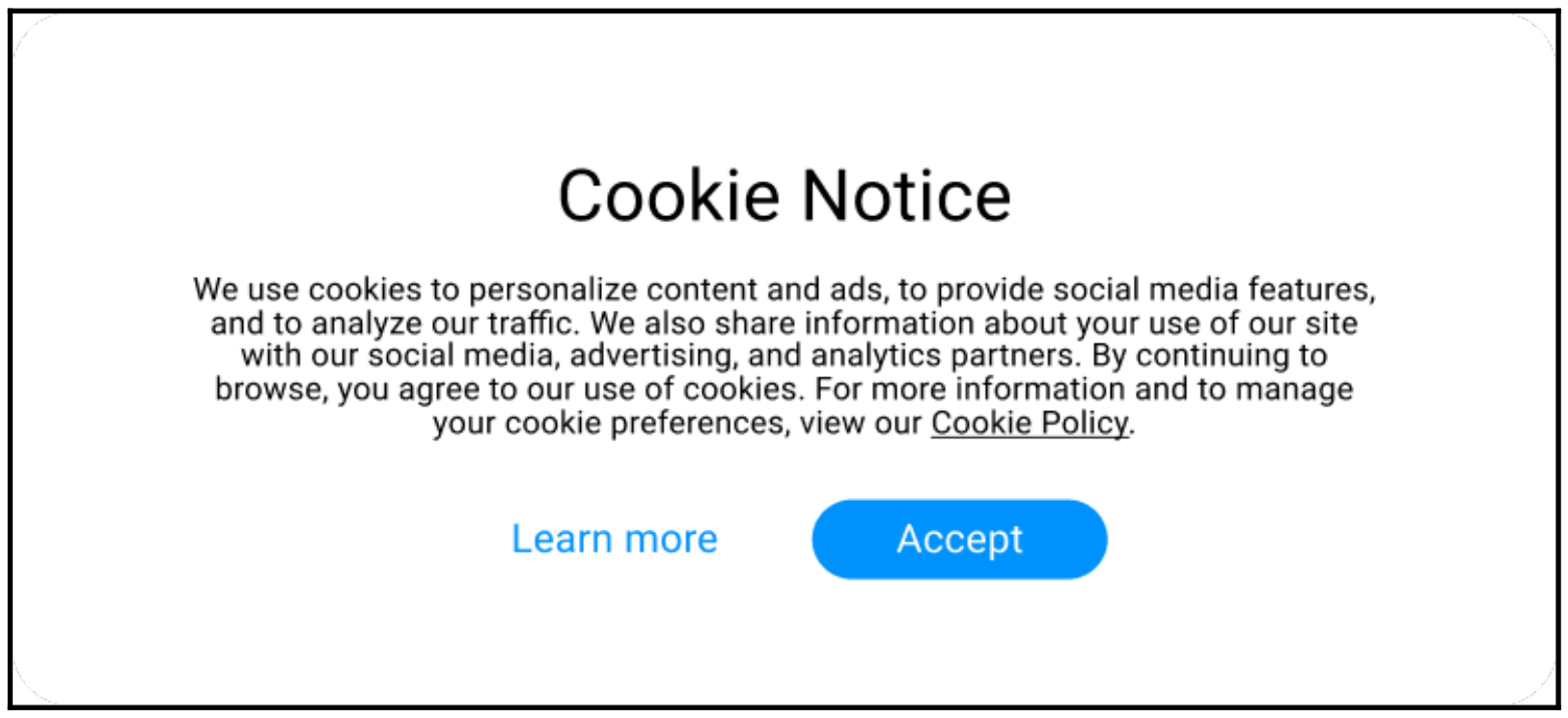

**Figure A.9**. ME.2: A Cookie Notice displaying "Accept" as a prominent blue button, while the "Learn more" option is visually de-emphasized as plain text.

### [ME.3*] Asymmetric Effort Required for Different Privacy Protection Levels

**Definition:**

- The privacy choice interface requires users to take more steps for more privacy-protective actions than for less privacy-protective actions, potentially manipulating users’ decisions.

**Evaluation Questions:**

- Does taking the privacy-protective action (e.g., rejecting cookies) take the same amount of effort/steps as taking less privacy-protective actions (e.g., accepting all the cookies)?
- Are privacy-protective options hidden under additional layers compared to less privacy-protective ones?

**Examples:**

- **Ineffective**
  - When presented with a cookie notice, it only takes the user one step to accept the use of all cookies by clicking the “Accept” button, but the user needs multiple steps for more privacy-protective preferences (1) “Learn more” 2) Click “Cookie Preferences” 3) Modify the cookie settings individually by category 4) Click “Save settings” (Figure A.10).

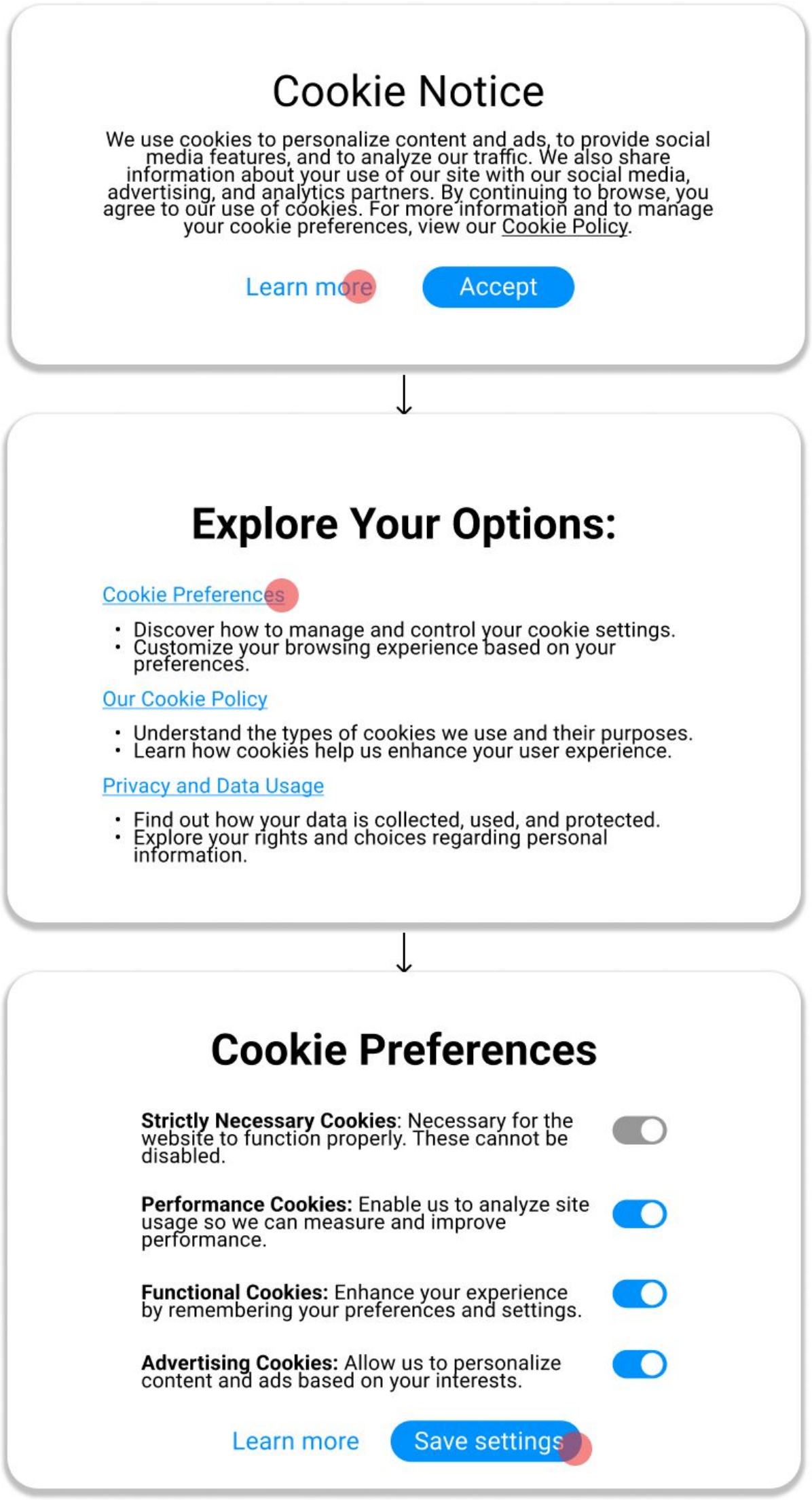

**Figure A.10.** ME.3*: An interface where users engage in a 4-step process in order to adjust cookie preferences versus a 1-click process for accepting cookies.

### [ME.4*] Non-Privacy Protective Defaults

**Definition:**

- Privacy choices that default to low privacy options, requiring users to take action to increase their privacy protection.

**Evaluation Questions:**

- Does the system or service offer default privacy settings that are **less privacy-protective** than other options, requiring users to adjust them for higher levels of protection manually?

**Examples:**

- **Ineffective**

- The option to collect personal data for personalized ads is turned on by default in a mobile application.
    - By default, the service is sharing users’ data with third parties.

### [ME.5*] Unexpected Choice Alteration

**Definition:**

- Privacy choice interfaces in which selecting one option unexpectedly changes other settings without the user’s awareness or consent.

**Evaluation Questions:**

- Are choices either **independent of one another** or their **connection has been clearly articulated**?
- Are users clearly notified about all changes to their settings, **even those they did not directly select**?
- Do **presets or hierarchical choice** interfaces clearly convey the choices associated with each top-level setting?

**Examples:**

- **Effective**
    - When a user changes a privacy setting to disable all third-party sharing, they are provided a prompt notifying them that this will also disable the sale of information to third parties.
- **Ineffective**
    - When a user opts in to allow the use of their activity to show customized ads, the system silently adjusts the sharing of personal data with third parties setting, without notifying the user.